\documentclass{article}
\usepackage[T1]{fontenc}

\usepackage{geometry}
\usepackage{setspace}

\usepackage[style = chem-acs]{biblatex}
\usepackage{graphicx}
\usepackage{amsmath,amssymb}
\usepackage{booktabs}
\usepackage{float}
\newfloat{scheme}{htbp}{los}
\floatname{scheme}{Scheme}
\newfloat{chart}{htbp}{loc}
\floatname{chart}{Chart}
\newfloat{graph}{htbp}{loh}

\usepackage[version = 4]{mhchem}

\usepackage{hyperref}
\hypersetup{
    colorlinks=true,
    linkcolor=blue,
    filecolor=magenta,
    urlcolor=cyan,
    pdfpagemode=UseNone,
    }
\usepackage{authblk}
\usepackage{orcidlink}

\newcommand*\authorWithOrcid[3][]{%
  \author[#1]{#3\,\orcidlink{#2}}%
}

\newcommand*\doctitle[1]{%
  \title{#1}%
  \hypersetup{pdftitle={#1}}%
}

\authorWithOrcid[1,2]{0000-0002-6371-2123}{Harlan Heilman}
\authorWithOrcid[2]{0000-0001-6459-5208}{Kas Andrle}
\authorWithOrcid[2]{0000-0002-1649-9876}{Qi Zhang}
\authorWithOrcid[1,3]{0000-0003-2047-8418}{Brian A. Collins}
\authorWithOrcid[2]{0000-0002-2242-2648}{Thomas J. Ferron\textsuperscript{*}}

\affil[1]{Department of Physics and Astronomy, Washington State University, Pullman, WA}
\affil[2]{Lawrence Berkeley National Laboratory, Berkeley, CA}
\affil[3]{Department of Materials Science, Washington State University, Pullman, WA}

\date{\textsuperscript{*}Email \href{mailto:tjferron@lbl.gov}{tjferron@lbl.gov}}

\hypersetup{pdfauthor={Harlan Heilman, Kas Andrle, Qi Zhang, Brian A. Collins, Thomas J. Ferron}}

\DeclareSourcemap{\maps[datatype=bibtex]{\map{
    \step[fieldsource=note, match=\regexp{_eprint:|Added\s+by\s+Beaver}, final]
    \step[fieldset=note, null]}}}
\doctitle{Spectroscopy from resonant soft X-ray scattering with a Kramers-Kronig consistent transition basis}

\begin{document}

\maketitle

% The author's abstract from main.tex (c4b3f24) with four phrase-level changes, each required by a decision of 2026-12-17.
%   1. "without a NEXAFS measurement"  ->  "without NEXAFS standards of the pure components"
%      (the claim is standard-free; the transmission of each film is part of the fit, and the SOG fit starts from TEY NEXAFS)
%   2. "PS-b-PMMA"  ->  "PS-\textit{b}-PMMA"
%   3. "regardless of the initial peak representation"  ->  "whether the peaks start from NEXAFS or from random positions"
%   4. "we track individual transitions in spin-on-glass lithographic underlayers as a function of the curing dose"
%      ->  "we resolve individual transitions through the depth of an uncured and a cured spin-on-glass lithographic underlayer film"
%      (two films, no dose dependence)
% Nothing else is changed. Title options, for the author to choose (main.tex keeps the first).
%   a. Direct spectroscopy extraction from RSoXS
%   b. Standard-free optical constants from resonant soft X-ray scattering
%   c. Spectroscopy of buried chemical states from resonant soft X-ray scattering
\begin{abstract}
Buried nanostructures and chemical states are critical to the emergent function of organic materials in applications from devices to lithographic patterning. Resonant soft X-ray scattering (RSoXS) is one of the few techniques with demonstrated sensitivity to such states. Quantitative analysis is nonetheless hindered by the need for high-quality optical constants, which are commonly derived from separate near-edge X-ray absorption fine structure (NEXAFS) spectroscopy. Here we show that resonant optical constants can be extracted from RSoXS itself, without NEXAFS standards of the pure components, by representing the optical response with Gaussian-Dawson basis functions that are refined within the analysis. We first apply this approach in transmission mode by fitting the integrated scattering intensity of PS-\textit{b}-PMMA films. The same optical constants are recovered whether the peaks start from NEXAFS or from random positions, and they capture spectral features attributable to film damage that are absent from the NEXAFS standards. In reflection mode, we resolve individual transitions through the depth of an uncured and a cured spin-on-glass lithographic underlayer film. Both applications show that the optical response needed to model RSoXS experiments may deviate from spectroscopically measured optical standards. These results suggest that RSoXS is capable of structure-resolved NEXAFS of otherwise inaccessible chemical and structural environments.
\end{abstract}

\section*{Keywords}
RSoXS, RSoXR, CD-RSoXS, P-RSoXS, P-RSoXR, NEXAFS, Optical Constants

% Drafted 2026-12-18 from the author's Introduction in main.tex (c4b3f24) and notes/claims.md (C57 to C64, C5).
% The work of Li et al. on pattern-enhanced RSoXS is not cited, at the author's instruction (2026-12-17).
% Rewritten 2026-12-18 in the read-back with the author (notes/readback.md). Four paragraphs. 1, the index is borrowed from NEXAFS.
% 2, reflectivity and the free per-energy fit. 3, the optical response expanded on a basis. 4, this work, the transitions as the basis.
\section{Introduction}

Every resonant X-ray technique draws its contrast from the complex index of refraction across an absorption edge, and that index is rarely measured by the technique itself but borrowed from absorption spectroscopy. Resonant soft X-ray scattering (RSoXS), now an established probe of buried nanostructure\cite{grabnerResonantSoftXRay2025, collinsResonantSoftXray2021, adeNEXAFSMicroscopyResonant2008} in organic electronics,\cite{yanCorrelatingEfficiencyNanomorphology2012, jiaoQuantitativeMorphologyPerformance2017, tumblestonInfluenceMolecularOrientation2014, delongchampResonantSoftXray2025} microelectronics\cite{freychetReconstructingThreedimensionalLatent2019, zhangCharacterizationLatentImage2024, sundayDepthProfilingChemical2026} and therapeutics,\cite{grabnerMolecularWeightIndependentPolysoap2024, rongpipiResonantXrayScattering2021} is a case in point. Its quantitative analysis takes the optical constants of each component from near-edge X-ray absorption fine structure (NEXAFS) spectroscopy of a separately prepared reference film\cite{yanAccurateFacileDetermination2013, wattsCalibratedNEXAFSSpectra2011, wattsCalculationKramersKronigTransform2014, labXrayAtlasWSU} and holds them fixed.\cite{ferronSpectralAnalysisResonant2017} A NEXAFS spectrum, however, records the absorption of one film in one state, weighted by its detection mode, whereas the scatterer may differ from that film in its interfaces, in its strata or domains, and in the damage it has accumulated, and for volatile solvents, new oxidation states or strained conformations no reference film can be made.\cite{zhongProbingMorphologyChemistry2021} The energy dependence of the scattered intensity is determined by the same optical constants and is measured on the sample of interest.

In transmission RSoXS the reference constants are generally retained, whereas resonant soft X-ray reflectivity commonly does without them, treating the optical constants of each layer as unknown and refining them independently at every measured energy on a common structure.\cite{wangResonantSoftXray2007, mezgerMolecularOrientationSoft2011, sundayDepthProfilingChemical2026} The free fit needs no reference spectrum, but it adds two optical constants per structure with every energy, and more for anisotropic media with tensor optical constants. The constants at different energies are unrelated in the fit, so nothing constrains them to satisfy the Kramers-Kronig (KK) relations, and the fitted values must still be interpreted as chemistry or orientation. The same free fit could be applied to transmission RSoXS at the same cost. In practice few energies are measured, and the spectrum between them is not recovered.

Expanding the optical response on a basis in which the real and imaginary parts are linked by the KK relations is an established alternative to fitting unrelated constants. Pole expansions of the permittivity are used to model dispersive media in time-domain electromagnetics,\cite{minghuihanModelDispersiveMedia2006} and oscillator models are standard in spectroscopic ellipsometry.\cite{desousamenesesStructureLatticeDynamics2006} For spectra of arbitrary shape, Kuzmenko parameterized the absorption at each node of an energy mesh and obtained the dispersion by the KK transform,\cite{kuzmenkoKramersKronigConstrained2005} and Stone et al.\ brought this triangle basis to resonant reflectivity, refining optical constants together with structure across an edge.\cite{stoneKramersKronigConstrainedModeling2012, mackeMagneticReflectometryHeterostructures2014, dipaloAttosecondAbsorptionReflection2024} It has recently been applied to the buried oxide of Josephson junctions,\cite{corbaeProbingCoordinationEnvironments2026} and a blind fit of the index across the Fe L$_3$ edge follows the same logic.\cite{dvortsovaBlindFitModeling2024} A mesh basis assumes nothing about the spectrum, but its parameter count grows with the sampling. Linear response theory offers a physical alternative, in which the resonant optical response is a sum over the transition dipole moments responsible for it, each with its own energy, width and strength.

Here we express the resonant optical response as a finite sum of transitions on an ionization step edge, each a Gaussian in $\beta$ paired with its KK-conjugate Dawson function in $\delta$. We refine the parameters of these Gaussian-Dawson basis functions (GDBFs) against the RSoXS measurement. From the transmission integrated scattering intensity (ISI) of polystyrene-\textit{block}-poly(methyl methacrylate) (PS-\textit{b}-PMMA) films, we demonstrate that a fit started from randomly placed GDBFs converges on the same optical constants as one started from NEXAFS. In reflection, from the reflectivity of an uncured and a cured spin-on-glass (SOG) film, we track the relative strengths of the transitions between the films and through their depth. These results suggest that RSoXS can measure the spectroscopy of chemical and structural environments within nanostructures that are otherwise inaccessible.

% Rewritten 2026-12-18 in the read-back with the author (notes/readback.md). Two paragraphs, the Gaussian-Dawson basis
% functions and the step edge. The author's earlier text is in main.tex and in notes/model_before_20261218.tex.
% The line-shape argument (Gaussian against Lorentzian) is left to the Supporting Information at his instruction.
\section{Gaussian-Dawson basis function model}
\begin{figure}[t]
    \centering
    \includegraphics[width=\linewidth]{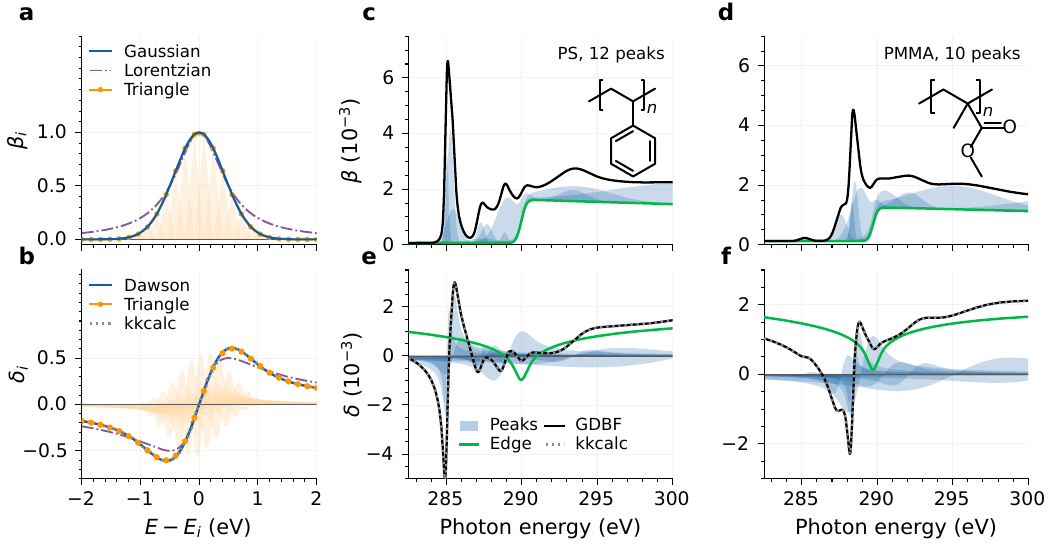}
    \caption{Gaussian-Dawson basis functions (GDBFs). \textbf{a} A single resonance $\beta_i$ of unit height and 1 eV full width at half maximum as a Gaussian, as the Lorentzian damped driven oscillator, and as the sum of 26 triangle bases (shaded, nodes marked). \textbf{b} The corresponding $\delta_i$ from the Dawson function and the triangle basis, overlaid on a numerical KK transform of the Gaussian (dotted). \textbf{c, d} Construction of $\beta(E)$ for PS (12 peaks) and PMMA (10 peaks) from Gaussian peaks (shaded) on the continuum step edge (green), fitted to the NEXAFS of Yan et al.\cite{yanAccurateFacileDetermination2013} \textbf{e, f} The corresponding $\delta(E)$ from the sum of Dawson functions (shaded) and the edge dispersion (green), overlaid on the KKcalc transform of the assembled $\beta(E)$ (dotted).}
    \label{fig:hero}
\end{figure}

In the GDBF model the complex index of refraction, $n=1-\delta+i\beta$, is an ionization step edge plus a sum of transitions,
\begin{equation}
    n(E)=1-\Big[\delta_{\mathrm{edge}}(E)+\sum_i\delta_i(E)\Big]+i\Big[\beta_{\mathrm{edge}}(E)+\sum_i\beta_i(E)\Big].
    \label{eq-decomp}
\end{equation}
In linear response theory the resonant response is a sum over transitions.\cite{kuzykNonlinearOpticsStudents2017} The KK transform is linear, so each term of Eq.~\eqref{eq-decomp} carries its own KK pair. Each transition is a Gaussian in $\beta$, whose KK conjugate is the Dawson function $D(u)=\exp(-u^{2})\int_0^{u}\exp(t^{2})\,\mathrm{d}t$,
\begin{equation}
    \beta_i(E)=\frac{A_i}{w_i\sqrt{\pi}}\exp\!\left(-u_i^{2}\right),\qquad
    \delta_i(E)=\frac{2A_i}{\pi w_i}\,D\!\left(u_i\right),\qquad
    u_i=\frac{E-E_i}{w_i},
    \label{eq-gauss}
\end{equation}
with $w_i=\Gamma_i/(2\sqrt{\ln 2})$ for a full width at half maximum $\Gamma_i$. Figure~\ref{fig:hero}a,b presents one such pair for a transition of unit height and 1 eV width. The dispersion passes through zero at the transition energy, with a minimum below it and a maximum above. Equation~\eqref{eq-gauss} is a KK pair for any choice of parameters and is evaluated as a special function, with no integration over the spectrum and no extrapolation beyond the measured range. It agrees with a numerical KK transform of the Gaussian. A transition is described by its energy $E_i$, its width $\Gamma_i$ and its oscillator strength $A_i$. The oscillator strength is the area under $\beta_i$ and is proportional to the squared transition dipole moment. The Kuzmenko-Stone triangle basis needs 26 coefficients to reproduce the same peak.\cite{stoneKramersKronigConstrainedModeling2012}

The edge joins the bare-atom absorption below and above the ionization threshold, $\beta_{\mathrm{pre}}$ and $\beta_{\mathrm{post}}$, which are set by the stoichiometry and density of the film,\cite{biggsAnalyticalApproximationsXray1988, henkeXRayInteractionsPhotoabsorption1993}
\begin{equation}
    \beta_{\mathrm{edge}}(E)=\beta_{\mathrm{pre}}(E)+\tfrac{1}{2}\left[\beta_{\mathrm{post}}(E)-\beta_{\mathrm{pre}}(E)\right]\left[1+\mathrm{erf}\!\left(\frac{E-E_s}{w_s}\right)\right],
    \label{eq-edge}
\end{equation}
where $E_s$ is the step energy and $w_s$ its width in the convention of $w_i$. Its dispersion $\delta_{\mathrm{edge}}$ is computed by a numerical KK transform of $\beta_{\mathrm{edge}}$\cite{wattsCalculationKramersKronigTransform2014} (Methods). Figure~\ref{fig:hero}c,d presents $\beta(E)$ of polystyrene (PS) and poly(methyl methacrylate) (PMMA) built from Eq.~\eqref{eq-decomp}, the edge plus twelve and ten GDBFs, fitted to the NEXAFS of Yan et al.\cite{yanAccurateFacileDetermination2013} The corresponding $\delta(E)$ (Figure~\ref{fig:hero}e,f) agrees with the KKcalc transform of the assembled $\beta$.\cite{wattsCalculationKramersKronigTransform2014} Such a peak set is the multi-peak fit already common in NEXAFS analysis,\cite{gannQuickNEXAFSTool2016} and Eq.~\eqref{eq-gauss} gives the dispersion of its peaks with no KK transform. The tensor form for oriented films\cite{murciaQuantitativeBondTraceableResonant2026} and benchmarks of the KK routes (Figures S1 and S2) are given in the Supporting Information.

% Drafted 2026-12-17 from notes/outline.md (sixth revision) and notes/claims.md.
% Revised 2026-12-18 at the author's request, fit statistics and BIC values moved to the Supporting Information (Tables S3 to S10); no table sits in the main text.
\section{Results}
\subsection{Optical constants from integrated scattering intensity}

\begin{figure}[t]
    \centering
    \includegraphics[width=\linewidth]{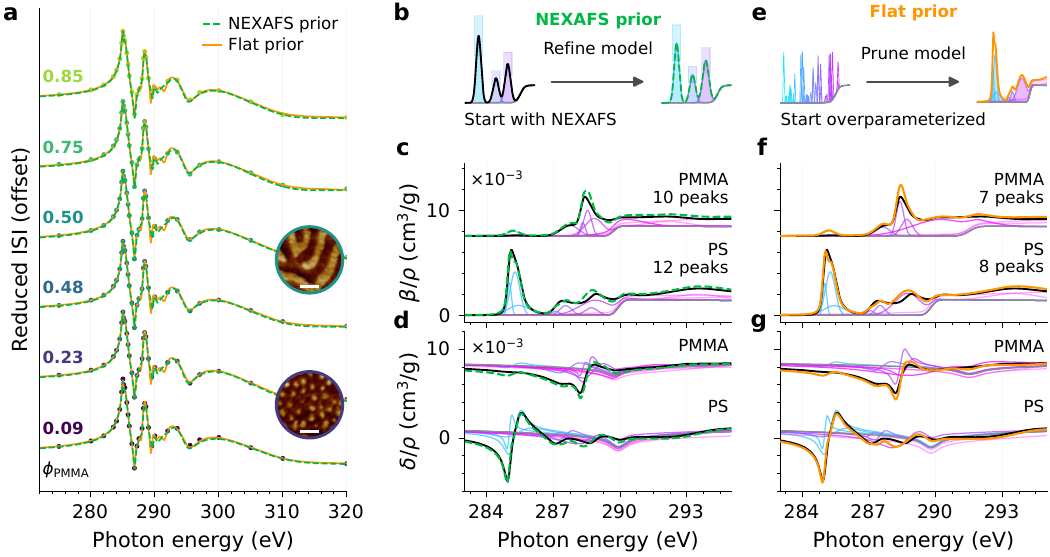}
    \caption{Optical constants of PS and PMMA recovered from the integrated scattering intensity (ISI). \textbf{a} Reduced ISI (Methods) of six PS-\textit{b}-PMMA films (markers, offset and labeled by PMMA volume fraction $\phi_{\mathrm{PMMA}}$) with the fits under the NEXAFS prior (dashed, reduced $\chi^{2}=1.5$) and the flat prior (solid, reduced $\chi^{2}=1.6$), where the reduced $\chi^{2}$ is taken over the ISI and transmission points with the reported uncertainties. The ISI are the measurements of Ferron et al.,\cite{ferronSpectralAnalysisResonant2017} reanalyzed here. Insets are AFM phase images of the $\phi_{\mathrm{PMMA}}=0.50$ (upper) and 0.23 (lower) films with 100 nm scale bars, adapted with permission from the same work. Copyright 2017 American Physical Society. \textbf{b} NEXAFS prior, in which the GDBFs fitted to NEXAFS are refined within bounds. \textbf{c} Specific refractivity $\beta/\rho$ and \textbf{d} $\delta/\rho$ of PS and PMMA (offset) under the NEXAFS prior, showing the fitted model (dashed), NEXAFS (black), the individual GDBFs drawn on the step edge and colored by transition energy, and the step edge (gray). \textbf{e} Flat prior, in which 40 randomly placed GDBFs per polymer are pruned by backward elimination. \textbf{f, g} As \textbf{c} and \textbf{d} for the flat prior (solid).}
    \label{fig:isi}
\end{figure}

We first apply the GDBF model to hyperspectral RSoXS in transmission, through the integrated scattering intensity (ISI) analysis of Ferron et al.\cite{ferronSpectralAnalysisResonant2017} In a two-phase film the ISI depends on the morphology only through a few energy-independent coefficients, so it needs no model of the structure and its energy dependence is set by the complex indices of the two phases. PS-\textit{b}-PMMA is a well-characterized first test, with reference optical constants tabulated for both blocks.\cite{yanAccurateFacileDetermination2013} We reanalyze the measurements of that work (the total scattering intensity in Figure 4 and the Supplemental Material of Ferron et al.), the ISI of six PS-\textit{b}-PMMA films with PMMA volume fraction $\phi_{\mathrm{PMMA}}$ from 0.09 to 0.85 at 33 energies from 270 to 320 eV (Figure~\ref{fig:isi}a) and the transmission measured on each film at the location of scattering. We keep the forward model of that work, including its fluorescence term (Methods), and refine the GDBFs of both polymers against the ISI and the transmission jointly (Table S1), by two routes. The NEXAFS prior starts from the peak sets fitted to NEXAFS in Figure~\ref{fig:hero}, and the flat prior starts from randomly placed GDBFs with no reference spectrum.

The NEXAFS prior (Figure~\ref{fig:isi}b) starts from the 12 PS and 10 PMMA GDBFs of Figure~\ref{fig:hero}. The energy, width and strength of each GDBF are confined to a feasibility domain about their NEXAFS values and refined, together with the energy and width of each step edge (Methods). These domains admit the differences expected between a reference film and the scatterer, such as a resonance saturated in the reference measurement or a different population of chemical states. The fit describes every film (Figure~\ref{fig:isi}a), with a reduced $\chi^{2}$ of 1.5 against 7.4 with the constants held at NEXAFS. Figure~\ref{fig:isi}c,d presents the refined specific refractivities $\beta/\rho$ and $\delta/\rho$ of PS and PMMA with NEXAFS. The PS spectrum keeps the form of NEXAFS, and the integrated absorption of its $\pi^{*}$ resonance is conserved. The largest departures from NEXAFS are in PMMA. The fit requires a PMMA peak at 285.19(7) eV (two standard deviations in parentheses) with 4.6(14) times its NEXAFS oscillator strength, which we assign to the C=C $\pi^{*}$ of beam-damaged PMMA.\cite{coffeyCharacterizationEffectsSoft2002, beetzSoftXrayRadiationdamage2003} We surmise that the scattering films and the reference film differ in accumulated damage. Near 288.5 eV, at the C=O $\pi^{*}$ resonance of PMMA, the absorption of both polymers also exceeds NEXAFS, and there the ISI constrains the two polymers mainly in combination.

The flat prior (Figure~\ref{fig:isi}e) uses no reference spectrum. Each polymer starts from 40 GDBFs at random energies and strengths, which are pruned by backward elimination, and the step edges are refined as before. A GDBF is removed whenever the fit without it has the lower Bayesian information criterion (BIC), and the elimination ends at 8 PS and 7 PMMA GDBFs (Figures S3 and S4). The result describes the same data (reduced $\chi^{2}=1.6$) and returns the same spectra (Figure~\ref{fig:isi}f,g). The two routes agree within the fit uncertainty. In $\beta$ they differ by an rms of 2.8\% for PS and 6.5\% for PMMA, and by no more than 3.8\% and 13.8\% of the spectrum maximum, both between 288.2 and 288.4 eV (Figure S5, Table S2). The flat prior arrives at the same PMMA peak, at 285.19(7) eV with 4.7(14) times the NEXAFS oscillator strength. Most of its other GDBFs likewise have a counterpart under the NEXAFS prior at nearly the same energy, most closely in the $\pi^{*}$ region (Figure S3), and every one of the 12 random starts recovers the PS $\pi^{*}$ resonance (Table S3). The widths of the GDBFs and the step energies agree less closely (Table S4). Both routes keep the form of NEXAFS and depart from it in the same places, by more than they differ from each other (Table S2). This is the behavior expected if both describe the material of the reference as it exists in the scattering films.

\subsection{Depth-resolved optical constants from reflectivity}
\begin{figure}[t]
    \centering
    \includegraphics[width=0.9\linewidth]{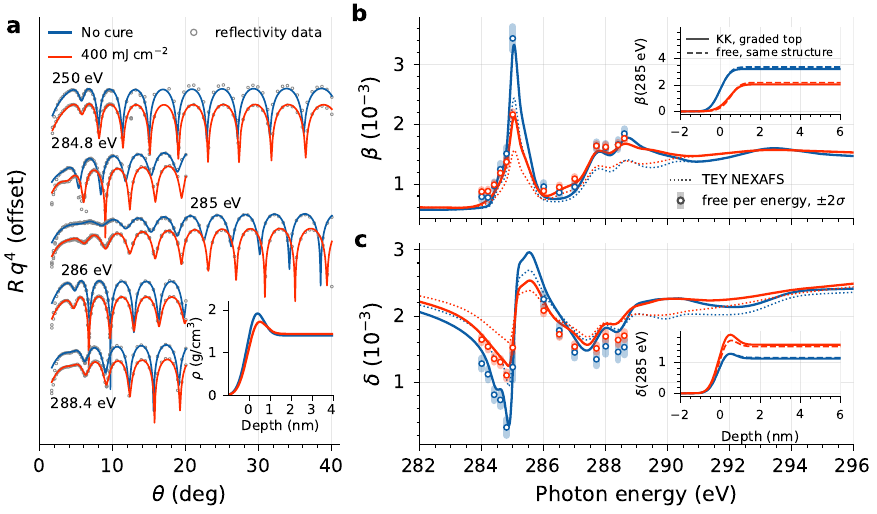}
    \caption{Depth-resolved optical constants of SOG underlayer films from s-polarized reflectivity. \textbf{a} Reflectivity ($Rq^{4}$, offset for clarity) at five of the 14 measured energies for the film with no cure (blue) and the film cured at 400 mJ/cm$^2$ (red), with the fits of the GDBF model with a graded surface layer (lines). The reflectivity and the TEY NEXAFS are the measurements of Zhang et al.\cite{zhangUnveilingChemicalHeterogeneity2026} Inset, the total density against depth below the film surface, with the surface roughness applied. \textbf{b} $\beta(E)$ and \textbf{c} $\delta(E)$ of the bulk of each film from the same fit (solid), the TEY NEXAFS of the film at the fitted densities (dotted), and the constants fitted freely at each energy for a uniform film (markers, bars $\pm 2\sigma$). Insets show $\beta$ and $\delta$ at 285 eV ($10^{-3}$) against depth for the GDBF model (solid) and for constants fitted freely at each energy on the same structure (dashed).}
    \label{fig:sog}
\end{figure}

We next apply the GDBF model in reflection, where the optical constants vary with depth. Figure~\ref{fig:sog}a presents the $s$-polarized reflectivity of two SOG underlayer films of about 36 nm on silicon with its native oxide, one uncured and one cured, at one energy below the edge and at 13 energies from 284.0 to 288.6 eV. The measurements are those of Zhang et al.,\cite{zhangUnveilingChemicalHeterogeneity2026} who fitted free optical constants at single energies, and serve here as a test case for the method. Each film is modeled as a bulk layer that grades through an error function into a thin surface layer. The index of each layer is built from its densities and the specific refractivities $\delta/\rho$ and $\beta/\rho$ of its components (Methods), so the fit separates the density of a layer from its spectrum.

We first follow that approach at all 14 energies, refining $\delta$ and $\beta$ of each layer independently at every energy (Figure~\ref{fig:sog}b,c, markers, for a uniform film). This reproduces the published result that the cured film requires a distinct surface layer (Table S5). Each added energy brings four new optical constants, two for each layer, so the 14 energies take 56 optical constants (77 parameters in all), and no KK relation links them from one energy to the next. The GDBF model describes the same energies with 11 optical parameters per film (32 in all). As under the NEXAFS prior of the ISI analysis, its GDBFs come from NEXAFS, here the TEY NEXAFS of each film fitted with 13 GDBFs on a step edge. Only the GDBFs expected to change are refined, through three multipliers for each layer that scale them in three energy groups between 284.0 and 289.9 eV, together with two densities for each layer and an energy offset (Methods). The other GDBFs and the step edge are held at their NEXAFS values. The refined bulk spectra (Figure~\ref{fig:sog}b,c, solid) pass through the constants fitted at each energy, whereas the TEY NEXAFS at the fitted densities (dotted) does not. The fit quality is close to that of the free constants, with a reduced $\chi^{2}$ of 27 against 24 for the uncured film and 8.0 against 5.9 for the cured film, on uncertainties from counting statistics alone.

The free constants and the GDBF model give the same picture where both are determined, and the GDBF model expresses it through groups of transitions. Between the films, the absorption at the $\pi^{*}$ resonance is lower in the bulk of the cured film by 36(2)\%, while that at 288.4 eV is unchanged (ratio 1.00(4)), consistent with the lower $\beta$ at 285 eV reported for the cured film.\cite{zhangUnveilingChemicalHeterogeneity2026} With depth, the $\pi^{*}$ group is depleted at the surface of the cured film (Figure~\ref{fig:sog}b, inset). Its multiplier falls from 1.58(6) in the bulk to zero at the surface and remains below 0.35 at two standard deviations. The constants fitted freely at each energy on the same structure (dashed) are consistent with this depletion but also admit an enhancement (Table S5), whereas the link between energies in the GDBF model fixes the sign. In the uncured film no change of the $\pi^{*}$ group with depth is resolved (Figure S6).

% Drafted 2026-12-17 from notes/outline.md (sixth revision) and notes/claims.md.
% Revised 2026-12-18 at the author's request, fit statistics and BIC values moved to the Supporting Information (Tables S3 to S10); no table sits in the main text.
\section{Discussion and conclusion}

The GDBF model has so far been refined against scattering in two geometries. In transmission, fits started from NEXAFS and from random GDBFs converge on the same optical constants. In reflection, the model agrees with constants fitted freely at each energy and uses a fifth of their optical parameters. The spectrum is determined better than the individual parameters behind it. The widths of the GDBFs and the energy of the step edge are the least constrained, and they vary most where the measured energies are sparse. A measurement fixes the optical constants only at its energies. Many spectra pass through the same values there, so what remains undetermined lies between the measured energies.

\begin{figure}[t]
    \centering
    \includegraphics[width=\textwidth]{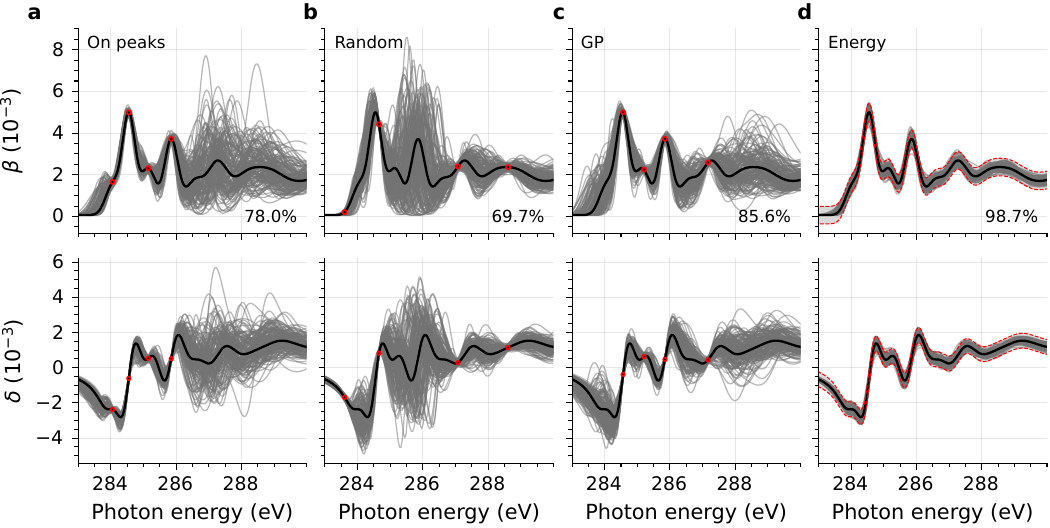}
    \caption{Energy sampling and the recoverable optical constants of a synthetic ten-transition carbon K-edge model (\ce{C8H8} stoichiometry). Top row $\beta(E)$, bottom row $\delta(E)$. Grey traces are posterior draws that agree with the simulated measurements (red), and the black trace is the ground truth. \textbf{a} Four energies on the leading resonance centers. \textbf{b} Four energies drawn uniformly at random. \textbf{c} Four energies selected greedily with a Gaussian process. \textbf{d} Continuous energy scan in 0.1 eV steps with a wider per-point uncertainty. Percentages give the fractional reduction, relative to the prior, of the variance in $n$ integrated over 283 to 290 eV.}
    \label{fig:sensitivity}
\end{figure}

Figure~\ref{fig:sensitivity} demonstrates this with a numerical experiment on a synthetic model of ten carbon K-edge transitions, in which $\beta$ and $\delta$ are measured at a set of energies and the spectra that remain admissible are drawn from the GDBF model. With four energies the admissible spectra fan out between the points, whether the energies sit on the leading resonances (Figure~\ref{fig:sensitivity}a), are drawn at random (Figure~\ref{fig:sensitivity}b), or are chosen optimally by a Gaussian process (Figure~\ref{fig:sensitivity}c). Four energies remove 78.0\% of the variance of $n$ over 283 to 290 eV when placed on the resonances, 53\% on average when drawn at random, and 85.6\% when chosen optimally. A tenfold gain in precision at the four resonance energies raises this only to about 83\%.
A continuous scan in 0.1 eV steps at the same total dose reaches 98.7\% despite its larger uncertainty at each point (Figure~\ref{fig:sensitivity}d). From about 12 energies in this window the choice of energies no longer matters (Table S8), and the ISI scan, with 21 energies there, lies in that regime. A fine scan also serves a scatterer that any single energy senses only weakly, such as a thin interfacial layer in reflectivity. Each energy places a weak constraint on its optical response, and the constraints from all energies together determine its spectrum. We therefore propose that the edge be scanned as finely as the experiment allows, in place of a few energies selected for contrast.\cite{collinsResonantSoftXray2021, dudenasHowRSoXS2025}

The GDBFs refined here came from fits to NEXAFS or from random placement, but they can also come from theory. Clustering the transitions calculated by density functional theory gives families of transitions, each of which combines into a basis function of the kind used here and can be traced to bonds of the molecule.\cite{murciaQuantitativeBondTraceableResonant2026} Such a set, refined quantitatively against NEXAFS, has been used to analyze scattering and to resolve the orientation and chemical state of molecules through the depth of a film.\cite{zotero-item-2198} That intermediate step ties the calculated transitions to a reference film, which need not be the material that scatters. We surmise that the clustered transitions could instead be refined directly against the scattering as GDBFs, with no NEXAFS step between the calculation and the measurement.

In conclusion, we have expressed the resonant optical response as a sum of Gaussian-Dawson basis functions on an ionization step edge and refined it against resonant scattering. From the transmission ISI of PS-\textit{b}-PMMA films, a fit started from randomly placed GDBFs converges on the same optical constants as one started from NEXAFS. From the reflectivity of an uncured and a cured SOG film, the model agrees with constants fitted freely at each energy and tracks the strength of one group of transitions between the films and through their depth. A numerical experiment indicates that a fine energy scan constrains the optical response more than any choice of a few energies. These results suggest that resonant scattering can supply the spectroscopy of otherwise inaccessible chemical and structural environments, with reference spectra serving as a starting point.

% Drafted 2026-12-18 from the Methods of main.tex (c4b3f24), with the corrections the author gave on 2026-12-17
% (transmission measured with the scattering, CMOS detector, two films) and the analyses added since (Tables S4 to S10).
\section{Methods}
\subsection{PS-\textit{b}-PMMA integrated scattering intensity}
The six PS-\textit{b}-PMMA films ($\phi_{\mathrm{PMMA}}$ from 0.09 to 0.85, 114 to 198 nm thick, on SiN windows) and their thicknesses and compositions are those of Ferron et al.\cite{ferronSpectralAnalysisResonant2017} The ISI at 33 energies from 270 to 320 eV was taken from the published supporting figures and checked against the archived data of one film (0.2\% agreement). The transmission of each film was measured at the location of scattering in the same experiment,\cite{ferronSpectralAnalysisResonant2017} relative to an open-beam scan, and converted to polymer optical density (OD) with uncertainty $0.02\,|\mathrm{OD}|+0.01$. The PS $\pi^{*}$ region (284.6 to 285.9 eV) was masked in the two PS-rich films, where the OD saturates. The NEXAFS reference is the tabulated PS and PMMA constants of Yan et al.,\cite{yanAccurateFacileDetermination2013} shifted by 0.11 eV onto the beamline energy scale.
ISI uncertainties are those reported, inflated per film by the Birge ratio of the reference model.

The forward model is that of Ferron et al.,\cite{ferronSpectralAnalysisResonant2017}
\begin{equation}
    I_s=\alpha^{2}E^{4}T_s\left[s_2|n_A-n_B|^{2}+s_1|n_A|^{2}+2\left(s_3\,\mathrm{Re}\,X+s_4\,\mathrm{Im}\,X\right)\right]+F_s(1-T_s),
    \label{eq-isi}
\end{equation}
with $X=n_A(n_B-n_A)^{*}$, $T_s=e^{-\mathrm{OD}_s}$, and the fluorescence amplitude $F_s$ held at its published value. The transmission in the fluorescence term is that of the model, and the term is applied at and above 283 eV.
 Figure~\ref{fig:isi}a shows each spectrum with the fluorescence removed and divided by $\alpha^{2}E^{4}T_s s_2$. The four film coefficients enter linearly and are solved exactly at every evaluation under a positive-semidefinite constraint, so the optimizer sees only the optical parameters. The index of each polymer is Eq.~\eqref{eq-decomp} with the bare-atom continuum, $E_s$ and $w_s$ refined, and an offset $c\,(285/E)^{2}$ in $\delta$ shared by both polymers. The edge dispersion $\delta_{\mathrm{edge}}$ was computed with KKcalc\cite{wattsCalculationKramersKronigTransform2014} from Eq.~\eqref{eq-edge} on a 0.05 eV grid from 250 to 400 eV, tabulated at $E_s$ from 287.5 to 292 eV in steps of 0.5 eV and $w_s$ from 0.28 to 4.2 eV (0.2 to 3 eV as a standard deviation), and interpolated in both.

The reference model was obtained by fitting the constants of Yan et al.\ by backward elimination from 20 Gaussians per polymer under the BIC, with at most three peaks in the PS $\pi^{*}$ window (284.4 to 286.2 eV), which gives 12 PS and 10 PMMA peaks. Under the NEXAFS prior each reference peak is bounded about its value ($\pm0.2$ eV in position, a factor of 1.5 in width, a factor of 2 in amplitude, and a factor of 10 for the PMMA peak near 285 eV) and refined in one bounded Levenberg-Marquardt fit. Under the flat prior 40 Gaussians per polymer (35 narrow over 283.4 to 290.6 eV and 5 broad over 288.5 to 307.5 eV) are placed uniformly at random with log-uniform heights over one decade and removed by backward elimination under $\mathrm{BIC}=\chi^{2}+k\ln N$ with the same PS cap, followed by a tight refit with restarts along the four softest modes. $N$ counts the ISI and unmasked OD points and $k$ the free optical parameters plus four coefficients per film. The lowest-BIC result of 12 random starts is shown (Table S3). Specific refractivities use $\rho_{\mathrm{PS}}=1.05$ and $\rho_{\mathrm{PMMA}}=1.18$ g/cm$^{3}$. Bounds, peak tables, and elimination paths are given in the Supporting Information.

Two spectra are compared over 283 to 300 eV by the rms of their difference as a percentage of the rms of their mean, and by their largest difference as a percentage of the spectrum maximum (Table S2). Uncertainty bands are the linearised covariance of the free optical parameters at each optimum, with the Birge-scaled uncertainties, propagated to $\beta$ and $\delta$ on a 0.05 eV grid. Parameter uncertainties quoted in parentheses are two standard deviations from the same covariance. Distances between the two routes use both bands in quadrature, and distances from NEXAFS use the band of the fit alone. The contribution of the transmission was assessed by removing the OD rows from the Jacobian at the flat-prior optimum (Table S1).

\subsection{SOG underlayer films and reflectivity}
The SOG underlayer films are those of Zhang et al.,\cite{zhangUnveilingChemicalHeterogeneity2026} a siloxane-based polymer with aryl and alkyl groups spin-coated to a 35 nm target on native-oxide silicon, one with no cure and one cured at 400 mJ/cm$^{2}$. s-polarized reflectivity was collected at beamline 11.0.1.2 of the Advanced Light Source on a CMOS detector at 250 eV and at 13 energies from 284.0 to 288.6 eV, and reduced with pxr-reduce,\cite{ALSRSOXSPxrreduce2026} with overlapping angular blocks stitched and uncertainties from counting statistics. TEY NEXAFS of each film, collected in the same study,\cite{zhangUnveilingChemicalHeterogeneity2026} supplies its optical model. The spectrum is normalized to the bare-atom absorption of a silsesquioxane network (SiO$_{1.5}$) and a carbon component (CH$_{1.5}$) below and above the edge and fitted with 13 GDBFs on a step edge, which is then held fixed. Its dispersion is the bare-atom $\delta$ plus a fast-Fourier-transform Hilbert transform of the difference between the fitted absorption edge and the bare-atom absorption.

Reflectivity is computed by the transfer matrix method implemented in refloxide (Code Availability) for air, SOG, SiO$_2$, and Si with tabulated substrate and oxide constants. Thicknesses, roughnesses, an angle offset, and a scale factor per energy are free. Each SOG layer has a carbon density, a network density, and three peak-group multipliers. Fourteen energies do not constrain 13 peaks individually, so the peaks are scaled in three groups (284.0 to 285.9, 285.9 to 287.5 and 287.5 to 289.9 eV), and those outside 284.0 to 289.9 eV keep their NEXAFS amplitudes. The surface layer is blended into the bulk by an error function of free depth and width. Nested models (a uniform film, and a surface layer with its own densities, with its own multipliers, or with both) are compared by BIC (Table S6, Figure S6). As a model-free check, $\delta$ and $\beta$ are refined independently at every energy for the bulk and for the surface layer. Fits use a trust-region algorithm with a soft-$\ell_1$ loss, whose robust cost stands in for $\chi^{2}$ in the BIC, with multiple starts over thickness and angle offset. Reduced $\chi^{2}$ values are the plain sum of squared residuals at the optimum over the degrees of freedom, with uncertainties from counting statistics. Parameter uncertainties are two standard deviations from the linearised covariance at the optimum, scaled by the reduced $\chi^{2}$. The $\pi^{*}$ multiplier of the cured surface layer sits on its lower bound of zero, and its limit is the value at which a refit with the multiplier held raises $\chi^{2}$ by four times the reduced $\chi^{2}$.

For the comparison with the single-energy analysis, one-layer and two-layer models were fitted to the 285 eV curve of each film alone, on our reductions of the data. The sign of the surface contrast was tested by holding the ratio of surface to bulk $\beta$ at 285 eV, or the $\pi^{*}$ absorption per carbon at the surface, at a fixed value and recording the change in BIC (Table S5). Each GDBF model was also refitted without the 250 eV curve from its stored optimum. The conclusions stated in the text are unchanged, while individual values shift, most of all the bulk density of the cured film, its $\pi^{*}$ multiplier, and the ratio of surface to bulk $\beta$ in the uncured film (Table S7).

\subsection{Sampling study}
The ground truth is ten GDBFs on a fixed continuum for \ce{C8H8} at 1.05 g/cm$^{3}$. Transition energies have Gaussian priors (0.20 to 0.28 eV) and widths and heights log-normal priors (0.25 and 0.35), centered on the truth. Each sparse design measures $\beta$ and $\delta$ at four energies with $\sigma=10^{-4}$, and the scan measures 71 points over 283 to 290 eV at $\sigma\sqrt{71/4}$ for equal dose. The designs are the leading resonance centers, uniformly random energies, a greedy Gaussian process with the prior covariance of $\beta$ and $\delta$ as its kernel, and the scan. Posteriors are sampled with 32 adaptive random-walk Metropolis chains, and the 200 random sets are scored with the linear-response form of the metric. The dependence on the number of energies $N$ (Table S8) uses the same linear-response form at equal total dose, with $\sigma\sqrt{N/4}$ per point and the median of 100 random sets. The resonance table and the sampler settings are given in the Supporting Information.

\section{Author Contributions}
H.H., T.J.F.\ and K.A.\ conceived the study. H.H.\ developed the optical model and software, performed the analysis, and wrote the manuscript. T.J.F.\ provided the PS-\textit{b}-PMMA scattering data. Q.Z., aided by K.A., provided the SOG reflectivity and NEXAFS data. B.A.C.\ supervised the work. All authors edited the manuscript.

\section{Acknowledgments}
This work was supported by the Department of Energy Early Career Research Program under Grant DE-SC0017923. Q.Z.\ and K.A.\ were supported by the Center for High Precision Patterning Science (CHiPPS), an Energy Frontier Research Center funded by the U.S.\ Department of Energy, Office of Science, Basic Energy Sciences. This research used resources of the Advanced Light Source, which also supported T.J.F.\ and is a DOE Office of Science User Facility under Contract No.\ DE-AC02-05CH11231. H.H.\ acknowledges an ALS Doctoral Fellowship in Residence, the George Duvall Physics Graduate Scholarship, and the Ned and Nancy Wogman Student Support Fund in Chemistry and Physics at Washington State University. The authors thank Dr.\ Cheng Wang of the Advanced Light Source for guidance in data collection and analysis.

\section{Data Availability}
The reduced ISI and transmission of the six PS-\textit{b}-PMMA films, the reduced SOG reflectivity and NEXAFS, and the fitted model parameters are available from the corresponding author upon reasonable request.

\section{Code Availability}
The optical model and the fitting code for the ISI and the reflectivity are available on GitHub (\href{https://github.com/ALS-RSOXS/lr-optical-models}{\nolinkurl{github.com/ALS-RSOXS/lr-optical-models}}), together with the line shapes (\href{https://github.com/ALS-RSOXS/lineshapes}{\nolinkurl{github.com/ALS-RSOXS/lineshapes}}) and the transfer matrix reflectivity package (\href{https://github.com/ALS-RSOXS/refloxide}{\nolinkurl{github.com/ALS-RSOXS/refloxide}}). The reflectivity reduction code is available on GitHub (\href{https://github.com/als-rsoxs/pxr-reduce}{github.com/als-rsoxs/pxr-reduce}).\cite{ALSRSOXSPxrreduce2026}

\printbibliography

% Supporting Information, appended for the arXiv version. supporting.tex builds the same content as a separate file.
\clearpage
\setcounter{page}{1}\renewcommand{\thepage}{S\arabic{page}}
\setcounter{figure}{0}\renewcommand{\thefigure}{S\arabic{figure}}\renewcommand{\theHfigure}{S\arabic{figure}}
\setcounter{table}{0}\renewcommand{\thetable}{S\arabic{table}}\renewcommand{\theHtable}{S\arabic{table}}
\setcounter{equation}{0}\renewcommand{\theequation}{S\arabic{equation}}\renewcommand{\theHequation}{S\arabic{equation}}
\begin{refsection}
\begin{center}
    {\LARGE Supporting Information for\\[0.5ex] Spectroscopy from resonant soft X-ray scattering with a Kramers-Kronig consistent transition basis\par}
\end{center}
\vspace{1em}

% Body of the Supporting Information. Input by supporting.tex (separate file) and by main.tex (appended after the references).
Figures, tables and equations of the main text are cited as such. A peak in this document is one Gaussian-Dawson basis function (GDBF) of the main text.

\section{Optical model details}
\subsection{Ensemble average and spectral decomposition}
Optical responses in macroscopic molecular and polymer material systems emerge from their ensemble of molecules and polymers within the film. Assuming the packing characteristics of nearby molecules and polymer chains do not disrupt or alter the electronic states and excitation energies, the individual molecular contributions sum linearly, weighted by their population representation within the ensemble. Generally, this can be expressed as the ensemble average over molecular configuration parameters $\{p_i\}$,
\begin{equation}
    n_{\mathrm{film}} = \left\langle n_{\mathrm{mol}} \right\rangle_{\{p_i\}}.
    \label{eq-ensemble}
\end{equation}
Most commonly these handle molecular orientation degrees of freedom, such as tilt angle or order parameters, and packing characteristics, such as density scaling. Multi-component films are constructed similarly from an effective medium approximation, but linear volume fraction weighted combinations are a good approximation for soft matter in the soft X-ray regime.\cite{collinsResonantSoftXray2021} Regardless, this presents the key to transforming the molecular response into the film optical constants that are used to describe scattering.

We expand the molecular response in its spectral (sum over states) representation of the linear response. In linear response theory, the molecular response is a sum over electronic transitions,\cite{kuzykNonlinearOpticsStudents2017} and the transition dipole moments (TDMs) are fixed by the initial and final states. Each basis function is therefore a causal response, and the real and imaginary parts of each term form a Kramers-Kronig pair without numerical integration or extraction.

\subsection{Line shape and comparison with the triangle basis}
Each resonant feature represents an ensemble of quantum transitions from tightly bound atomic states to unoccupied molecular orbitals, so the line shape assumes the convolution of fundamental lifetime broadening and thermal broadening from the ensemble of transitions.\cite{stohrNEXAFSSpectroscopy1992} When lifetime broadening is dominant, resonant features follow the Lorentzian line shape derived from the textbook damped driven harmonic oscillator.\cite{stohrNEXAFSSpectroscopy1992, kuzykNonlinearOpticsStudents2017} Phenomenologically, this is rarely the case, and ensemble broadening dominates, resulting in a Gaussian line shape profile. While the real component $\delta_i$ for the Lorentz oscillator can be derived from first principles, Gaussian bases require performing the KK transformation, resulting in the Dawson special function. This results in the functional pair of Eq.~2 of the main text.

The Dawson function is the Hilbert transform of the Gaussian, so Eq.~2 of the main text is a KK pair for any choice of parameters. It is evaluated as a special function, with no integration over the spectrum and no extrapolation beyond the measured range needed for its description. A peak is described by three physically meaningful parameters, its energy $E_i$, its width $\Gamma_i$, and its oscillator strength $A_i$, which is the area under $\beta_i$ and is proportional to the squared TDM. The height follows as $h_i=A_i/(w_i\sqrt{\pi})$. This approach requires well framed priors dictating the relative number of Gaussians, approximate positions, heights, and widths, information that can be derived either through experimental means or from calculations such as DFT.

This direct spectral decomposition presents directly interpretable parameters that map onto the individual quantum states associated with the resonant feature. The resonant energy immediately maps to the transition energy associated with the quantum states, and the amplitude is directly proportional to the oscillator strength and TDM.

The Kuzmenko-Stone triangle basis takes the opposite approach.\cite{kuzmenkoKramersKronigConstrained2005} It expands the whole spectrum in triangle functions with one coefficient per energy point, and Stone et al.\ needed 26 triangles to reproduce a single Gaussian.\cite{stoneKramersKronigConstrainedModeling2012} The count is set by the sampling needed for a good mesh, and the coefficients still have to be analyzed afterwards to recover any transition. The Gaussian peak does the same job with three parameters. Main-text Figure 1a,b compares the two on a single peak together with KKcalc,\cite{wattsCalculationKramersKronigTransform2014} and the accuracy and wall time of the KK routes are benchmarked in Figure~\ref{fig:kk-peaks}. At this node spacing the triangle sum cannot be told apart from the Gaussian in $\beta_i$ or from the Dawson function in $\delta_i$, while a Lorentzian of equal width retains 6\% of its peak absorption 2 eV from the center, where the Gaussian has fallen below $10^{-4}$. The dispersion of either line shape decays far more slowly, and the Dawson function is still 0.18 of the peak absorption at that distance, so each resonance contributes to $\delta$ well outside the energies at which it absorbs. The comparison is not one-sided. The triangle basis represents arbitrary shapes, which the peak expansion cannot, so it remains the better tool for exploratory work with no prior. The Gaussian peaks are the better choice when a transition manifold is available and instrument and disorder broadening dominate, and Lorentzian peaks are the choice for lifetime-dominated lines.

\subsection{Continuum}
Below the edge the absorption is nonresonant photoionization of lower shells and of the other elements in the film. At the edge the core electrons are ionized into the continuum, and above it the same channel continues as the post edge. The pre and post edge are smooth, are set by the stoichiometry and density, and each takes the same four-term polynomial form in reciprocal powers of the photon energy.\cite{biggsAnalyticalApproximationsXray1988, henkeXRayInteractionsPhotoabsorption1993} The ionization step joins the two. It is broadened by the core hole lifetime and by disorder, and every chemically inequivalent excitation center ionizes at a slightly different energy, so each species broadens the step differently. We fold all of this into a single step edge that is treated as the background,
\begin{equation}
    \beta_{\mathrm{edge}}(E)=\beta_{\mathrm{pre}}(E)+\tfrac{1}{2}\left[\beta_{\mathrm{post}}(E)-\beta_{\mathrm{pre}}(E)\right]\left[1+\mathrm{erf}\!\left(\frac{E-E_s}{w_s}\right)\right],
    \label{eq-si-edge}
\end{equation}
where the width $w_s$ is in the convention of the $1/e$ half width $w_i$ of Eq.~2 of the main text, $\sqrt{2}$ times the standard deviation of the step, and it adds the spread of site ionization energies in quadrature to the lifetime and instrumental broadening. How it is obtained is left to the researcher. DFT provides it with useful extra constraints, and a multi-peak fit of the measured spectrum works as well. The dispersion $\delta_{\mathrm{edge}}$ comes from a numerical KK transform\cite{wattsCalculationKramersKronigTransform2014} that is done before any fit (Figure~\ref{fig:kk-steps}). In the ISI fits $\beta_{\mathrm{pre}}$ and $\beta_{\mathrm{post}}$ are the bare-atom absorption of each polymer, which fixes the step height through the stoichiometry and density, and $E_s$ and $w_s$ are refined. The edge dispersion is tabulated once over $(E_s, w_s)$ and interpolated by displacement, so nothing is recomputed during a fit. A constant offset in the atomic scattering factor $f_1$, entering $\delta$ as $c\,(285/E)^2$ and shared by both polymers, is refined to absorb the sum-rule offset of the transform. For the SOG films $\beta_{\mathrm{pre}}$ is a line, and the step position, width and height are fitted with the peaks to the TEY spectrum of each film and then held fixed in the reflectivity fits.

\begin{figure}[htbp]
    \centering
    \includegraphics[width=\linewidth]{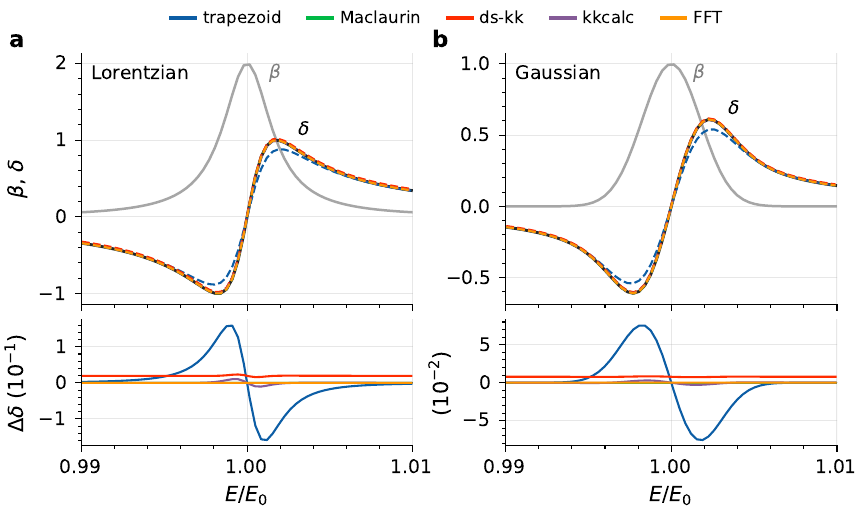}
    \caption{Kramers--Kronig transforms of a Lorentzian (\textbf{a}, half width 0.5 eV) and a Gaussian (\textbf{b}, standard deviation 0.5 eV, the peak of every fit) at $E_0$ = 284 eV, sampled on $10^5$ points from 100 to 10\,000 eV. Top, $\beta$ (grey), the analytic $\delta$ (black) and, dashed, $\delta$ from the trapezoid rule, Maclaurin's method, the doubly subtractive KK (ds-kk),\cite{yanAccurateFacileDetermination2013} kkcalc\cite{wattsCalculationKramersKronigTransform2014} and an FFT. Bottom, the residual of each from the analytic $\delta$. Maclaurin, ds-kk and kkcalc include the mirror of $\beta$ at $-E_0$, which is removed before the comparison.}
    \label{fig:kk-peaks}
\end{figure}

\begin{figure}[htbp]
    \centering
    \includegraphics[width=\linewidth]{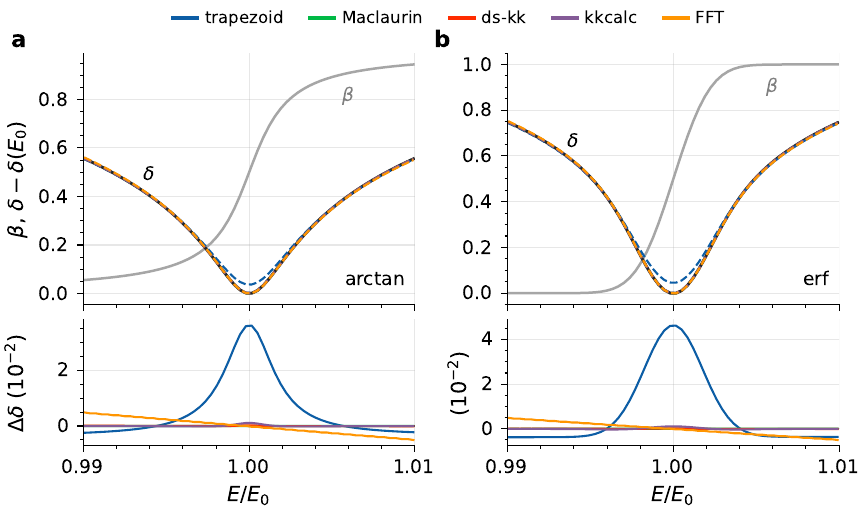}
    \caption{As Figure~\ref{fig:kk-peaks} for the arctan (\textbf{a}) and erf (\textbf{b}) steps, the integrals of those peaks. The erf step, $\Phi[(E-E_0)/\sigma]$, is the step of the continuum in the fits. A step's $\delta$ is set only up to a constant, so each $\delta$ is shifted to match the analytic $\delta$ on average within 3\% of $E_0$.}
    \label{fig:kk-steps}
\end{figure}

The peaks of Eq.~2 of the main text are one-sided Hilbert pairs, while the edge dispersion is computed by KKcalc on the odd-extended $\beta$. The two conventions differ by a smooth term (Figure~\ref{fig:kk-peaks}). The fitted $w_s$ of PS sits at 0.28 eV, the lowest width in the edge table, under both priors, so it is a floor of the tabulation. The offset $c$ was introduced to absorb the sum-rule offset of the transform ($4\times10^{-5}$), but it is weakly determined and trades against $E_s$ (Table~\ref{tab:si-edge}).

\subsection{Tensor form for oriented films}
The transition intensity depends on the angle between the TDM orientation and the electric field polarization vector,\cite{stohrNEXAFSSpectroscopy1992} so this basis enforces not only the Kramers-Kronig relations but also molecular, material, and dipole symmetries, producing the index of refraction tensor for free. Because each transition contributes a rank one tensor $\hat{\mu}_i\otimes\hat{\mu}_i$, every component of the optical tensor shares a single set of line shapes and differs only through the projection of each transition dipole moment. The anisotropic problem then reduces to one set of spectral parameters combined with order parameters such as molecular orientation, and the response is sparse in this basis where it is dense in the generic one.

As a tensor, the decomposition can be augmented so that the peak amplitudes follow $A_i(\mu_i,\vartheta_i,\varphi_i)$, where $\vartheta_i$ and $\varphi_i$ are the polar and azimuthal angles associated with the TDM orientation and $\mu_i$ is the transition dipole moment amplitude. This allows the amplitude to be decomposed into the $xx$, $yy$, and $zz$ components of the full tensor. Projecting the transition dipole moment onto the lab frame through its polar and azimuthal angles gives
\begin{equation}
    A_{i,xx}=\mu_i^{2}\sin^{2}\vartheta_i\cos^{2}\varphi_i,\qquad
    A_{i,yy}=\mu_i^{2}\sin^{2}\vartheta_i\sin^{2}\varphi_i,\qquad
    A_{i,zz}=\mu_i^{2}\cos^{2}\vartheta_i.
    \label{eq-tdm}
\end{equation}
Once the dipole is described in the molecular reference frame, each of the dipole orientations and their magnitudes can be refined to match experimental results,\cite{murciaQuantitativeBondTraceableResonant2026} with the film tensor following from Eq.~\eqref{eq-ensemble}.
Neither dataset of this work refines the orientation. The ISI model and the s-polarized reflectivity fits use a scalar index.

\clearpage
\section{Benchmarking the efficiency and accuracy of KK algorithms}

\clearpage
\section{PS-\textit{b}-PMMA optical models from the integrated scattering intensity}
\begin{figure}[!htbp]
    \centering
    \includegraphics[width=0.92\linewidth]{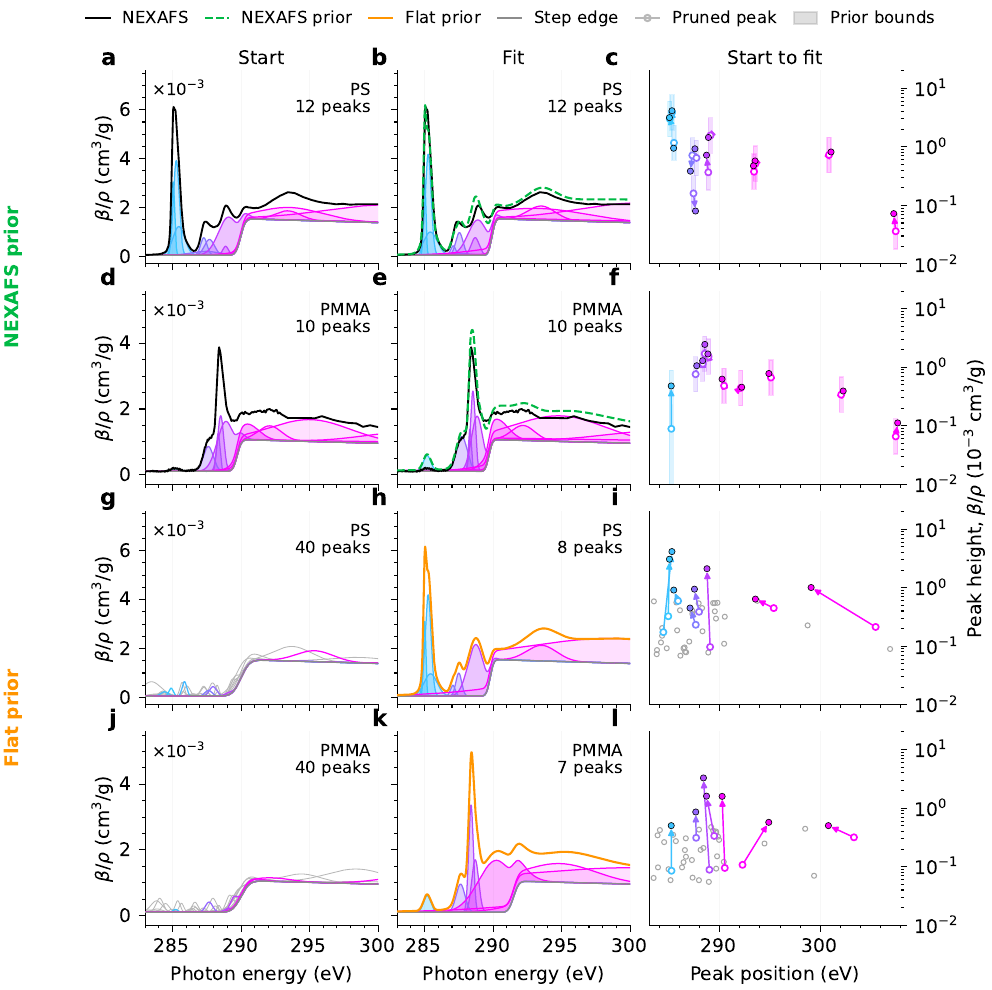}
    \caption{Construction of the PS and PMMA optical models under the two priors, NEXAFS prior (a to f) and flat prior (g to l). The first column is the start of each route, the second the fit to the ISI and transmission, and the third the position and height of every peak at the start (open) and at the fit (filled). Each peak is drawn on its step edge and far-field term (grey) and coloured by its fitted position, as in main-text Figure 2. The NEXAFS prior starts from the peaks fitted to the NEXAFS of Yan et al.\cite{yanAccurateFacileDetermination2013} (12 for PS, 10 for PMMA), each held within the shaded bounds of position ($\pm$0.2 eV), width (a factor of 1.5) and height (a factor of 2, and 10 for the PMMA peak near 285 eV). The flat prior starts from 40 peaks per polymer, 35 narrow peaks centred uniformly over 283.4 to 290.6 eV and 5 broad peaks over 288.5 to 307.5 eV, with heights drawn log-uniformly over one decade about $\beta = 2\times10^{-4}$, on a step edge at 290.0 eV before the step-edge scan. Grey peaks are removed by the BIC pruning of Figure~\ref{fig:si-pruning}. The flat-prior model is the lowest-BIC result of 12 random starts.}
    \label{fig:si-peaks}
\end{figure}

\begin{figure}[p]
    \centering
    \includegraphics[width=\linewidth]{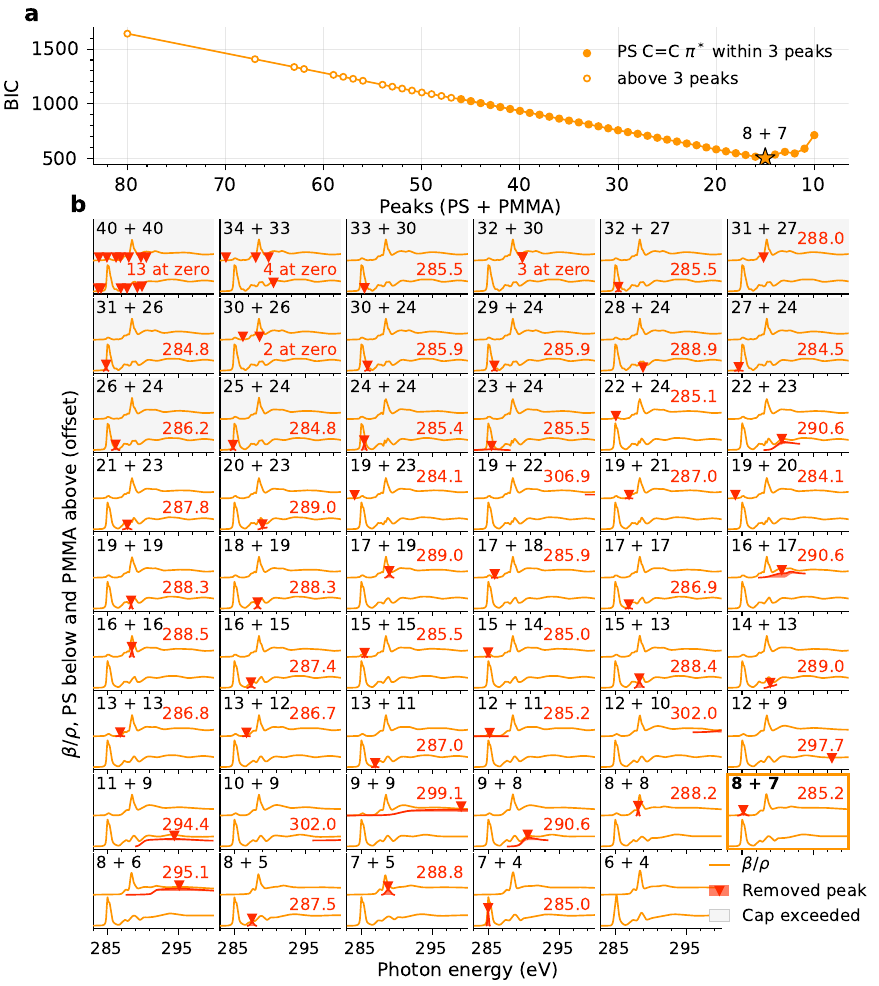}
    \caption{BIC pruning of the flat-prior model in Figure~\ref{fig:si-peaks}. \textbf{a} BIC of every elimination state against its total number of peaks. Open markers are states with more than three peaks in the PS C=C $\pi^*$ window (284.4 to 286.2 eV), which are excluded from selection, and the star is the selected state (8 + 7 peaks). \textbf{b} $\beta/\rho$ of PS (lower trace) and PMMA (upper trace, offset) at every state, labelled by its peak count (PS + PMMA). The peak removed on the way to the next state is shaded red and marked by a triangle, with its position (eV) beside the polymer it belongs to. Peaks whose height has fallen below $10^{-6}$ are removed together (at zero); otherwise the three removals with the lowest linearised $\chi^2$ cost are refit and the best is kept. Every state is refit after its removal. Shaded panels exceed the PS $\pi^*$ cap, and the outlined panel is the selected state, which is polished to give the final model.}
    \label{fig:si-pruning}
\end{figure}

\begin{figure}[htbp]
    \centering
    \includegraphics[width=\linewidth]{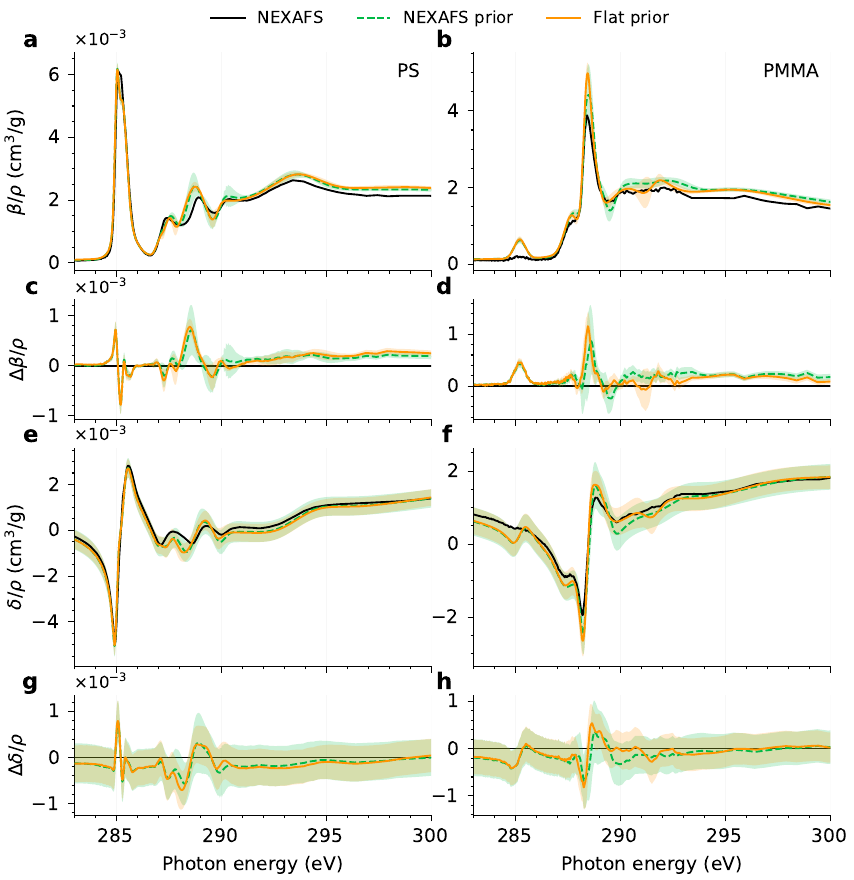}
    \caption{Specific refractivity of PS (a, c, e, g) and PMMA (b, d, f, h) from NEXAFS\cite{yanAccurateFacileDetermination2013} and from the ISI under the two priors. \textbf{a, b} $\beta/\rho$ and \textbf{e, f} $\delta/\rho$, with \textbf{c, d} and \textbf{g, h} their differences from NEXAFS. Bands are one standard deviation from the linearised parameter covariance. NEXAFS is shifted by $-0.11$ eV onto the beamline energy scale and divided by densities of 1.05 (PS) and 1.18 g/cm$^3$ (PMMA). The differences are quantified in Table~\ref{tab:si-percent}.}
    \label{fig:si-models}
\end{figure}

\clearpage
The spectra are refined against the ISI and the transmission of each film jointly. Table~\ref{tab:si-transmission} gives the contribution of the transmission, from the Jacobian of the fit with and without the optical density points. Table~\ref{tab:si-percent} compares the spectra recovered under the two priors with each other and with NEXAFS, and Table~\ref{tab:si-starts} lists the 12 random starts of the flat prior. In Tables~\ref{tab:si-starts} and~\ref{tab:si-edge} the $\chi^{2}$ and BIC are evaluated with the uncertainties scaled for each film by the Birge ratio of the reference model, the scale on which the models are selected (Methods). With the reported uncertainties the reduced $\chi^{2}$ of the NEXAFS-prior and flat-prior fits is 1.5 and 1.6 (main-text Figure 2).

\begin{table}[htbp]
    \centering
    \caption{Contribution of the transmission to the ISI fit, from the Jacobian at the flat-prior optimum (49 free optical parameters) with and without the optical density rows. The band is the linearised $1\sigma$ uncertainty of $\beta$ over 283 to 300 eV. The last two rows give $\chi^{2}$ on the reported uncertainties for the flat-prior fit and for a fit of the ISI alone.}
    \label{tab:si-transmission}
    \begin{tabular}{lcc}
        \toprule
        quantity & ISI and transmission & ISI alone \\
        \midrule
        smallest eigenvalue of $J^{\mathsf{T}}J$ & $6.05\times10^{-1}$ & $1.90\times10^{-2}$ \\
        directions with eigenvalue below 1 & 1 & 7 \\
        median band on $\beta$, PS (relative) & 1 & 4.0 \\
        median band on $\beta$, PMMA (relative) & 1 & 4.6 \\
        band at 285.1 eV, PS and PMMA (relative) & 1 & 1.5, 5.4 \\
        band at 288.5 eV, PS and PMMA (relative) & 1 & 2.6, 2.4 \\
        \midrule
        $\chi^{2}$ of the ISI (198 points) & 363 & 353 \\
        $\chi^{2}$ of the transmission (200 points) & 159 & 7528 \\
        \bottomrule
    \end{tabular}
\end{table}

\begin{table}[htbp]
    \centering
    \caption{Comparison of the recovered spectra over 283 to 300 eV. The rms is that of the difference as a percentage of the rms of the mean of the two spectra, and the peak is the largest difference as a percentage of the spectrum maximum, with its energy in eV. Distances are in standard deviations of the linearised fit uncertainty (both bands in quadrature between the two routes, the band of the fit alone against NEXAFS), given as the rms, the share of the range within $2\sigma$, and the largest value with its energy. NEXAFS is the reference model of 12 PS and 10 PMMA peaks, which reproduces the tabulated constants to 1.4\% (PS) and 1.3\% (PMMA) rms in $\beta$.}
    \label{tab:si-percent}
    \resizebox{\linewidth}{!}{%
    \begin{tabular}{llcccccc}
        \toprule
         & comparison & $\beta$ rms (\%) & $\beta$ peak (\%) & $\delta$ rms (\%) & $\delta$ peak (\%) & $\beta$ distance ($\sigma$) & $\delta$ distance ($\sigma$) \\
        \midrule
        PS & flat prior against NEXAFS prior & 2.8 & 3.8 at 288.25 & 5.1 & 5.4 at 288.00 & 0.6, 100\%, 1.6 at 283.80 & 0.1 \\
        PS & flat prior against NEXAFS & 10.6 & 12.3 at 285.15 & 19.4 & 20.8 at 285.05 & 3.0, 43\%, 5.5 at 284.20 & 0.5 \\
        PS & NEXAFS prior against NEXAFS & 9.2 & 12.1 at 285.15 & 17.5 & 20.0 at 285.05 & 3.8, 52\%, 14.5 at 283.00 & 0.4 \\
        PMMA & flat prior against NEXAFS prior & 6.5 & 13.8 at 288.40 & 9.1 & 28.3 at 288.55 & 0.6, 100\%, 1.2 at 292.95 & 0.2 \\
        PMMA & flat prior against NEXAFS & 12.4 & 30.0 at 288.45 & 14.7 & 38.8 at 288.25 & 2.8, 39\%, 6.1 at 285.30 & 0.5 \\
        PMMA & NEXAFS prior against NEXAFS & 13.1 & 22.7 at 288.60 & 15.3 & 32.6 at 288.25 & 3.2, 28\%, 5.7 at 285.30 & 0.4 \\
        \bottomrule
    \end{tabular}}
\end{table}

\begin{table}[htbp]
    \centering
    \caption{The 12 random starts of the flat prior, ordered by BIC, each compared with the NEXAFS-prior fit ($\chi^{2}=51.4$, BIC 620.1). Columns give the rms difference in $\beta$ over 283 to 300 eV as in Table~\ref{tab:si-percent} and the difference in $\beta$ integrated over 284.4 to 286.2 eV. Starts 5, 6, 8 and 12 reach the same optimum, which is the fit shown in the main text.}
    \label{tab:si-starts}
    \resizebox{\linewidth}{!}{%
    \begin{tabular}{cccccccc}
        \toprule
        start & $\chi^{2}$ & BIC & peaks (PS, PMMA) & \multicolumn{2}{c}{PS (\%)} & \multicolumn{2}{c}{PMMA (\%)} \\
         & & & & $\beta$ rms & 284.4 to 286.2 eV & $\beta$ rms & 284.4 to 286.2 eV \\
        \midrule
        5, 6, 8, 12 & 60.5 & 503.5 & 8, 7 & 2.8 & $-0.2$ & 6.5 & $+1.9$ \\
        3 & 57.1 & 518.1 & 8, 8 & 5.3 & $-0.3$ & 10.1 & $+2.0$ \\
        2, 7, 10 & 60.8 & 521.8 & 8, 8 & 3.6 & $-0.3$ & 5.7 & $+2.1$ \\
        9 & 119.6 & 526.7 & 7, 6 & 5.3 & $+0.6$ & 8.7 & $+0.9$ \\
        4 & 61.4 & 540.3 & 8, 9 & 5.2 & $-1.1$ & 9.1 & $+5.4$ \\
        1 & 80.3 & 541.3 & 9, 7 & 11.6 & 0.0 & 14.9 & $+1.8$ \\
        11 & 92.1 & 553.1 & 8, 8 & 12.2 & $+0.2$ & 17.8 & $+1.2$ \\
        \bottomrule
    \end{tabular}}
\end{table}

Table~\ref{tab:si-edge} repeats the fits with the bounds on the step edge widened to the range of the edge table ($E_s$ from 287.5 to 292 eV, $w_s$ from 0.28 to 4.2 eV) and $|c|\leq5\times10^{-4}$, against 288.5 to 291.5 eV, 0.28 to 2.8 eV and $|c|\leq10^{-4}$ in the fits of main-text Figure 2. The PS $\pi^{*}$ peaks (285.01, 285.26 and 285.44 eV) are unchanged to 0.01 eV in every row, and the increase of $s_2$ is stable. Of the 12 random starts of the flat prior, three reach a second minimum with the PMMA edge at 289.37 eV (BIC 522).

\begin{table}[htbp]
    \centering
    \caption{Fits of the ISI and transmission with the original and the widened bounds on the step edge and the offset $c$. Peaks are PS + PMMA, and the $s_2$ increase is relative to the fit with the constants frozen at NEXAFS.}
    \label{tab:si-edge}
    \resizebox{\linewidth}{!}{%
    \begin{tabular}{lccccccc}
        \toprule
        fit & peaks & $\chi^{2}$ & BIC & PS $E_s$, $w_s$ (eV) & PMMA $E_s$, $w_s$ (eV) & $c$ ($10^{-4}$) & $s_2$ increase (\%) \\
        \midrule
        NEXAFS prior & 12 + 10 & 51.4 & 620.1 & 289.91, 0.28 & 289.70, 0.28 & $-1.0$ & 20 to 24 \\
        NEXAFS prior, wide & 12 + 10 & 51.4 & 620.1 & 289.91, 0.28 & 289.70, 0.28 & $-1.1$ & 20 to 24 \\
        flat prior & 8 + 7 & 60.5 & 503.5 & 289.78, 0.30 & 291.50, 0.42 & $-1.0$ & 13 to 17 \\
        flat prior, wide & 8 + 7 & 58.1 & 501.1 & 289.77, 0.28 & 291.75, 0.28 & $-1.9$ & 14 to 18 \\
        flat prior, wide, second edge start & 8 + 7 & 58.1 & 501.1 & 289.43, 0.57 & 291.71, 0.28 & $-0.5$ & 14 to 19 \\
        flat prior, wide, second random start & 8 + 7 & 62.3 & 505.3 & 289.82, 0.28 & 288.81, 0.28 & $-4.4$ & 15 to 19 \\
        \bottomrule
    \end{tabular}}
\end{table}

\clearpage
\section{SOG surface-layer models}
Table~\ref{tab:si-single} collects the fits at 285 eV alone and the tests in which the contrast between the surface layer and the bulk is held at a fixed value (Methods). Table~\ref{tab:si-sog} compares the nested GDBF models of the two SOG films and the per-energy fits. The surface layer is blended into the bulk by $\tfrac{1}{2}\,\mathrm{erfc}[(z-d_t)/(\sqrt{2}w)]$, and each layer has the index $n=\rho_{\mathrm{SiO}}\,n_{\mathrm{SiO_{1.5}}}+\rho_{\mathrm{C}}\,[\,\mathrm{continuum}+\mathrm{fixed\ peaks}+\sum_g m_g G_g\,]$ with $g$ the three peak groups. Table~\ref{tab:si-no250} repeats the GDBF fits without the 250 eV curve.

\begin{table}[htbp]
    \centering
    \caption{Single-energy and all-energy fits of the SOG films. Each row gives the change in BIC of the stated model or constraint relative to its comparison, so a negative value favors the stated model. The single-energy fits follow the analysis of Zhang et al.\cite{zhangUnveilingChemicalHeterogeneity2026} on the same measurements. The ratio 1.49 is read approximately from the surface layer reported there. In the uncured fit with the ratio held at 1.30, the $\pi^{*}$ absorption per carbon at the surface is 0.26 of the bulk.}
    \label{tab:si-single}
    \resizebox{\linewidth}{!}{%
    \begin{tabular}{llc}
        \toprule
        film & model or constraint, and its comparison & change in BIC \\
        \midrule
        uncured & 285 eV alone, two layers against one layer & $+14$ \\
        uncured & all energies, GDBF model, graded surface layer against a uniform film & $-648$ \\
        uncured & all energies, GDBF model, surface $\beta$ at 285 eV held at 1.30 times the bulk & $-3.7$ \\
        \midrule
        cured & 285 eV alone, two layers against one layer (fitted surface $\beta$ 1.22 times the bulk) & $-125$ \\
        cured & 285 eV alone, cost of a depleted and of an enhanced surface & 56.8 and 54.1 \\
        cured & 14 energies, constants free at each energy, surface $\beta$ at 285 eV pinned at 1.25 times the bulk & $+4.5$ \\
        cured & all energies, GDBF model, surface $\beta$ at 285 eV held at 1.49 times the bulk & $+134$ \\
        cured & the same, with the surface density capped & $+308$ \\
        cured & all energies, GDBF model, $\pi^{*}$ absorption per carbon at the surface pinned at 1.25 times the bulk & $+314$ \\
        \bottomrule
    \end{tabular}}
\end{table}

\begin{table}[htbp]
    \centering
    \caption{Robust BIC of the SOG reflectivity models. Density, Spectrum and Both name what the surface layer holds apart from the bulk (its densities, its peak-group multipliers, or both).}
    \label{tab:si-sog}
    \begin{tabular}{lccc}
        \toprule
        model & parameters & uncured & cured \\
        \midrule
        Uniform & 25 & 7306 & 5695 \\
        Density & 29 & 7087 & 5445 \\
        Spectrum & 30 & 6707 & 4269 \\
        Both (main-text Figure 3) & 32 & 6657 & 4206 \\
        Per energy, uniform & 47 & 5750 & 4316 \\
        Per energy, graded & 77 & 5449 & 2930 \\
        \bottomrule
    \end{tabular}
\end{table}

\begin{table}[htbp]
    \centering
    \caption{GDBF fits of the SOG films with all 14 energies and with the 250 eV curve removed (13 energies). Each model was refitted from its stored optimum. The surface values are the parameters of the surface layer before it is blended into the bulk, so the densities are not those of the profile in main-text Figure 3a. Uniform, Density and Both are the models of Table~\ref{tab:si-sog}.}
    \label{tab:si-no250}
    \resizebox{\linewidth}{!}{%
    \begin{tabular}{lcccccc}
        \toprule
         & \multicolumn{3}{c}{uncured} & \multicolumn{3}{c}{cured} \\
        quantity & & 14 energies & 13 energies & & 14 energies & 13 energies \\
        \midrule
        BIC, Uniform & & 7305.7 & 6856.2 & & 5695.0 & 5075.4 \\
        BIC, Density & & 7086.6 & 6605.4 & & 5444.7 & 4887.5 \\
        BIC, Both & & 6657.4 & 6261.8 & & 4205.6 & 3546.5 \\
        \midrule
        \multicolumn{7}{l}{Both} \\
        bulk $\beta$ at 285 eV ($10^{-3}$) & & 3.23 & 3.21 & & 2.07 & 2.11 \\
        bulk density (g/cm$^{3}$) & & 1.40 & 1.41 & & 1.44 & 1.55 \\
        bulk $\pi^{*}$ multiplier & & 1.49 & 1.47 & & 1.58 & 1.31 \\
        surface $\beta$ at 285 eV ($10^{-3}$) & & 3.37 & 1.96 & & 0.69 & 0.65 \\
        surface density (g/cm$^{3}$) & & 3.11 & 2.40 & & 2.39 & 2.22 \\
        surface $\pi^{*}$ multiplier & & 0.34 & 0.19 & & 0.00 & 0.00 \\
        surface over bulk $\beta$ at 285 eV & & 1.04 & 0.61 & & 0.33 & 0.31 \\
        surface over bulk $\beta/\rho$ at 285 eV & & 0.47 & 0.36 & & 0.20 & 0.21 \\
        \midrule
        bulk $\beta$ at 285 eV, cured over uncured & \multicolumn{6}{c}{0.639 (14 energies), 0.656 (13 energies)} \\
        \bottomrule
    \end{tabular}}
\end{table}

\begin{figure}[htbp]
    \centering
    \includegraphics[width=\linewidth]{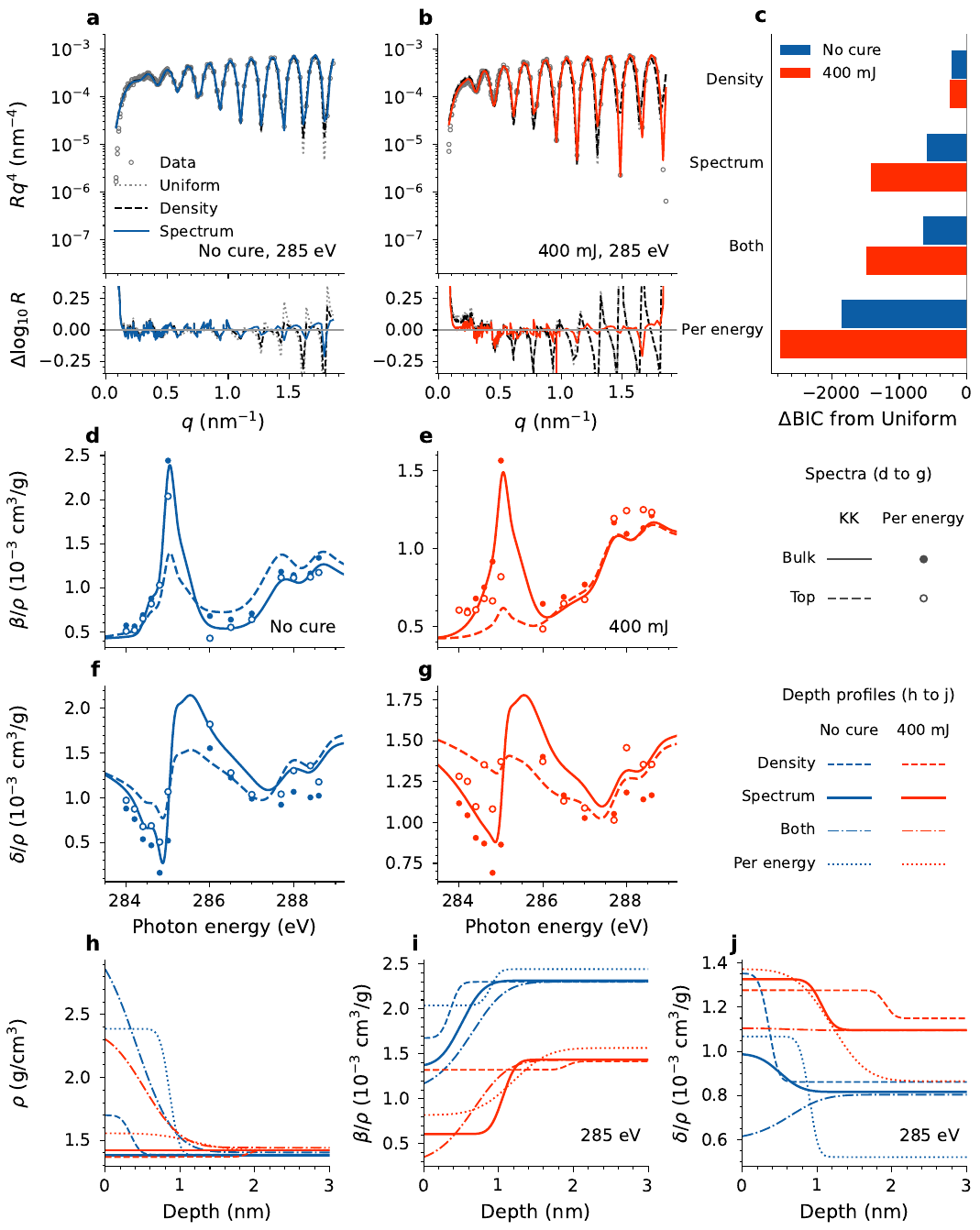}
    \caption{Which part of the SOG surface layer the reflectivity requires. \textbf{a, b} $Rq^{4}$ at 285 eV with the Uniform, Density and Spectrum fits, and their residuals beneath. \textbf{c} BIC relative to Uniform. \textbf{d to g} Specific refractivity $\beta/\rho$ and $\delta/\rho$ of the bulk and the surface layer of the Spectrum model (lines) and of the per-energy graded fit (markers). \textbf{h to j} Total density, $\beta/\rho$ and $\delta/\rho$ at 285 eV against depth below the film surface, without the surface roughness. The per-energy fit has no density of its own. Its bulk is given the bulk density of the Spectrum model and its surface layer is scaled by $\delta_{\mathrm{top}}/\delta_{\mathrm{bulk}}$ at 250 eV, the composition taken as unchanged.}
    \label{fig:si-sog}
\end{figure}

\clearpage
\section{Energy sampling}
Table~\ref{tab:si-sweep} gives the variance reduction against the number of energies for each sampling design of main-text Figure 4.

\begin{table}[htbp]
    \centering
    \caption{Variance reduction (\%) against the number of energies $N$ in the 283 to 290 eV window at equal total dose ($\sigma=10^{-4}\sqrt{N/4}$ per point), from the linear-response form of the metric. The random column is the median of 100 sets with its quartiles. These values differ from the posterior-sampled values of main-text Figure 4. The on-peak design was run up to $N=8$ and the Gaussian-process design up to $N=48$.}
    \label{tab:si-sweep}
    \begin{tabular}{ccccc}
        \toprule
        $N$ & uniform & on peaks & Gaussian process & random (quartiles) \\
        \midrule
        2 & 8.7 & 51.1 & 72.9 & 28.7 (14.6 to 43.0) \\
        3 & 20.4 & 61.8 & 81.4 & 40.6 (28.7 to 54.2) \\
        4 & 38.4 & 82.9 & 88.7 & 58.3 (47.7 to 70.1) \\
        5 & 67.0 & 88.7 & 92.4 & 68.4 (56.8 to 78.6) \\
        6 & 86.0 & 94.1 & 95.0 & 80.8 (68.8 to 87.2) \\
        8 & 90.2 & 98.2 & 98.2 & 89.6 (82.2 to 93.8) \\
        10 & 97.3 &  & 99.1 & 95.8 (92.2 to 97.6) \\
        12 & 98.6 &  & 99.2 & 98.2 (96.9 to 98.7) \\
        16 & 99.1 &  & 99.2 & 98.8 (98.3 to 99.0) \\
        24 & 99.2 &  & 99.2 & 99.0 (98.9 to 99.1) \\
        36 & 99.2 &  & 99.2 & 99.1 (99.1 to 99.1) \\
        48 & 99.2 &  & 99.3 & 99.1 (99.1 to 99.2) \\
        71 & 99.2 &  &  & 99.2 (99.1 to 99.2) \\
        106 & 99.2 &  &  & 99.2 (99.1 to 99.2) \\
        141 & 99.2 &  &  & 99.2 (99.2 to 99.2) \\
        \bottomrule
    \end{tabular}
\end{table}

\clearpage
\section{Further checks on the ISI constants}
Table~\ref{tab:si-count} tests whether the departure of the ISI constants from NEXAFS follows from the smaller number of peaks kept by the flat prior. The NEXAFS reference was refitted by backward elimination down to 8 PS and 7 PMMA peaks. At seven peaks the PMMA NEXAFS fit keeps no peak near 285 eV, while the seven-peak flat-prior fit of the ISI places one at 285.19 eV.

\begin{table}[htbp]
    \centering
    \caption{Rms differences in $\beta/\rho$ and $\delta/\rho$ over 283 to 300 eV, in $10^{-3}$ cm$^{3}$/g.}
    \label{tab:si-count}
    \resizebox{\linewidth}{!}{%
    \begin{tabular}{lcc}
        \toprule
        comparison & PS ($\beta/\rho$, $\delta/\rho$) & PMMA ($\beta/\rho$, $\delta/\rho$) \\
        \midrule
        NEXAFS with 8 and 7 peaks against NEXAFS with 12 and 10 & 0.02, 0.02 & 0.02, 0.02 \\
        NEXAFS with 8 and 7 peaks against the tabulated constants & 0.04, 0.04 & 0.02, 0.02 \\
        flat prior against NEXAFS & 0.23, 0.22 & 0.21, 0.18 \\
        NEXAFS prior against NEXAFS & 0.20, 0.20 & 0.22, 0.19 \\
        flat prior against NEXAFS prior & 0.06, 0.06 & 0.11, 0.11 \\
        \bottomrule
    \end{tabular}}
\end{table}

Table~\ref{tab:si-spacing} lists the departure of the recovered $\beta$ from NEXAFS in each interval between adjacent ISI energies.

\begin{table}[htbp]
    \centering
    \caption{Departure of the recovered $\beta$ from NEXAFS against the spacing of the ISI energies. Each row is the interval between adjacent ISI energies, with the rms difference in $\beta$ within it as a percentage of the $\beta$ maximum, for the flat prior against NEXAFS and against the NEXAFS prior. The rank correlation between spacing and the departure from NEXAFS is $-0.44$ (PS) and $-0.37$ (PMMA) over 30 intervals from 280 to 320 eV, so the departure does not grow where the sampling is sparse.}
    \label{tab:si-spacing}
    \begin{tabular}{cccccc}
        \toprule
         & & \multicolumn{2}{c}{PS (\%)} & \multicolumn{2}{c}{PMMA (\%)} \\
        interval (eV) & spacing (eV) & NEXAFS & NEXAFS prior & NEXAFS & NEXAFS prior \\
        \midrule
        280.0 to 282.0 & 2.0 & 0.3 & 0.1 & 0.2 & 0.2 \\
        282.0 to 283.5 & 1.5 & 0.5 & 0.2 & 0.4 & 0.1 \\
        283.5 to 284.0 & 0.5 & 0.8 & 0.3 & 0.6 & 0.1 \\
        284.0 to 284.5 & 0.5 & 1.2 & 0.2 & 0.7 & 0.0 \\
        284.5 to 284.8 & 0.3 & 2.0 & 0.1 & 2.0 & 0.2 \\
        284.8 to 285.0 & 0.2 & 7.5 & 0.3 & 6.2 & 0.1 \\
        285.0 to 285.1 & 0.1 & 8.1 & 0.3 & 9.7 & 0.4 \\
        285.1 to 285.3 & 0.2 & 9.1 & 0.2 & 11.5 & 0.6 \\
        285.3 to 285.6 & 0.3 & 2.2 & 0.6 & 8.2 & 0.4 \\
        285.6 to 285.8 & 0.2 & 2.3 & 0.2 & 3.0 & 0.0 \\
        285.8 to 286.0 & 0.2 & 1.2 & 0.1 & 1.5 & 0.1 \\
        286.0 to 286.4 & 0.4 & 0.4 & 0.1 & 1.6 & 0.3 \\
        286.4 to 286.8 & 0.4 & 0.4 & 0.1 & 1.9 & 0.5 \\
        286.8 to 287.2 & 0.4 & 1.3 & 0.6 & 1.8 & 0.3 \\
        287.2 to 287.5 & 0.3 & 3.5 & 1.2 & 3.5 & 1.1 \\
        287.5 to 288.0 & 0.5 & 0.9 & 1.9 & 3.5 & 2.4 \\
        288.0 to 288.2 & 0.2 & 3.5 & 2.2 & 2.7 & 4.1 \\
        288.2 to 288.4 & 0.2 & 9.1 & 3.6 & 17.3 & 10.8 \\
        288.4 to 288.6 & 0.2 & 11.9 & 2.0 & 27.5 & 11.5 \\
        288.6 to 289.0 & 0.4 & 7.8 & 0.4 & 9.5 & 5.2 \\
        289.0 to 289.5 & 0.5 & 2.0 & 1.0 & 1.9 & 3.3 \\
        289.5 to 290.0 & 0.5 & 2.3 & 1.2 & 1.6 & 4.9 \\
        290.0 to 292.0 & 2.0 & 1.0 & 1.2 & 2.7 & 3.9 \\
        292.0 to 293.5 & 1.5 & 2.3 & 0.3 & 3.2 & 3.5 \\
        293.5 to 295.5 & 2.0 & 3.5 & 0.6 & 5.0 & 1.0 \\
        295.5 to 297.0 & 1.5 & 3.2 & 0.8 & 4.9 & 0.7 \\
        297.0 to 300.0 & 3.0 & 4.3 & 1.1 & 3.6 & 2.0 \\
        300.0 to 305.0 & 5.0 & 2.7 & 0.4 & 2.4 & 1.5 \\
        305.0 to 310.0 & 5.0 & 1.6 & 0.2 & 4.0 & 0.8 \\
        310.0 to 320.0 & 10.0 & 0.5 & 0.5 & 1.4 & 1.1 \\
        \bottomrule
    \end{tabular}
\end{table}

\clearpage
\printbibliography

@article{minghuihanModelDispersiveMedia2006,
	title = {Model dispersive media in finite-difference time-domain method with complex-conjugate pole-residue pairs},
	volume = {16},
	copyright = {https://ieeexplore.ieee.org/Xplorehelp/downloads/license-information/IEEE.html},
	issn = {1531-1309},
	url = {http://ieeexplore.ieee.org/document/1603585/},
	doi = {10.1109/LMWC.2006.869862},
	number = {3},
	urldate = {2026-12-19},
	journal = {IEEE Microwave and Wireless Components Letters},
	author = {Han, Minghui and Dutton, Robert W. and Fan, Shanhui},
	month = mar,
	year = {2006},
	note = {Added by Beaver: 2026-12-19},
	pages = {119--121},
}

@article{zhangUnveilingChemicalHeterogeneity2026,
	title = {Unveiling chemical heterogeneity in underlayer materials via resonant soft {X}-ray reflectivity},
	volume = {25},
	issn = {2708-8340, 2708-8340},
	url = {https://www.spiedigitallibrary.org/journals/journal-of-micro-nanopatterning-materials-and-metrology/volume-25/issue-03/034602/Unveiling-chemical-heterogeneity-in-underlayer-materials-via-resonant-soft-X/10.1117/1.JMM.25.3.034602.full},
	doi = {10.1117/1.JMM.25.3.034602},
	number = {03},
	urldate = {2026-12-19},
	journal = {Journal of Micro/Nanopatterning, Materials, and Metrology},
	author = {Zhang, Qi and Andrle, Kas and Ferron, Thomas J. and Kostko, Oleg and Lüttgenau, Bernhard and Gullikson, Eric and La Fontaine, Bruno and Ruiz, Ricardo and Van Driessche, Veerle and Guerrero, Douglas J. and Wang, Cheng},
	month = jul,
	year = {2026},
	note = {Added by Beaver: 2026-12-19},
	pages = {1--8},
}

@article{beetzSoftXrayRadiationdamage2003,
	title = {Soft {X}-ray radiation-damage studies in {PMMA} using a cryo-{STXM}},
	volume = {10},
	issn = {0909-0495},
	url = {//journals.iucr.org/paper?ph2014},
	doi = {10.1107/S0909049503003261},
	language = {en},
	number = {3},
	journal = {Journal of Synchrotron Radiation},
	publisher = {International Union of Crystallography},
	author = {Beetz, T. and Jacobsen, C.},
	month = may,
	year = {2003},
	note = {Added by Beaver: 2026-12-19},
	pages = {280--283},
}

@article{coffeyCharacterizationEffectsSoft2002,
	title = {Characterization of the effects of soft {X}-ray irradiation on polymers},
	volume = {122},
	copyright = {https://www.elsevier.com/tdm/userlicense/1.0/},
	issn = {03682048},
	url = {https://linkinghub.elsevier.com/retrieve/pii/S0368204801003425},
	doi = {10.1016/S0368-2048(01)00342-5},
	language = {en},
	number = {1},
	urldate = {2026-12-19},
	journal = {Journal of Electron Spectroscopy and Related Phenomena},
	author = {Coffey, T and Urquhart, S.G and Ade, H},
	month = jan,
	year = {2002},
	note = {Added by Beaver: 2026-12-19},
	pages = {65--78},
}

@article{dvortsovaBlindFitModeling2024,
	title = {Blind fit modeling of soft x-ray resonant reflectivity maps in nanoscale epitaxial iron oxide multilayers},
	volume = {135},
	issn = {0021-8979, 1089-7550},
	url = {https://pubs.aip.org/jap/article/135/5/055302/3261924/Blind-fit-modeling-of-soft-x-ray-resonant},
	doi = {10.1063/5.0187303},
	language = {en},
	number = {5},
	urldate = {2026-12-19},
	journal = {Journal of Applied Physics},
	author = {Dvortsova, Polina A. and Korovin, Alexander M. Mikhailovich and Ukleev, Victor and Suturin, Sergey M.},
	month = feb,
	year = {2024},
	note = {Added by Beaver: 2026-12-19},
	pages = {055302},
}

@article{desousamenesesStructureLatticeDynamics2006,
	title = {Structure and lattice dynamics of binary lead silicate glasses investigated by infrared spectroscopy},
	volume = {352},
	issn = {00223093},
	url = {https://linkinghub.elsevier.com/retrieve/pii/S0022309306001888},
	doi = {10.1016/j.jnoncrysol.2006.02.004},
	language = {en},
	number = {8},
	urldate = {2026-12-19},
	journal = {Journal of Non-Crystalline Solids},
	author = {De Sousa Meneses, D. and Malki, M. and Echegut, P.},
	month = jun,
	year = {2006},
	note = {Added by Beaver: 2026-12-19},
	pages = {769--776},
}

@article{yanAccurateFacileDetermination2013,
	title = {Accurate and {Facile} {Determination} of the {Index} of {Refraction} of {Organic} {Thin} {Films} {Near} the {Carbon} 1s {Absorption} {Edge}},
	volume = {110},
	issn = {0031-9007, 1079-7114},
	url = {https://link.aps.org/doi/10.1103/PhysRevLett.110.177401},
	doi = {10.1103/PhysRevLett.110.177401},
	language = {en},
	number = {17},
	urldate = {2022-07-18},
	journal = {Physical Review Letters},
	author = {Yan, Hongping and Wang, Cheng and McCarn, Allison R. and Ade, Harald},
	month = apr,
	year = {2013},
	pages = {177401},
}

@article{wangResonantSoftXray2007,
	title = {Resonant soft x-ray reflectivity of organic thin films},
	volume = {25},
	issn = {0734-2101, 1520-8559},
	url = {https://pubs.aip.org/jva/article/25/3/575/244062/Resonant-soft-x-ray-reflectivity-of-organic-thin},
	doi = {10.1116/1.2731352},
	language = {en},
	number = {3},
	urldate = {2024-07-16},
	journal = {Journal of Vacuum Science \& Technology A: Vacuum, Surfaces, and Films},
	author = {Wang, Cheng and Araki, Tohru and Watts, Benjamin and Harton, Shane and Koga, Tadanori and Basu, Saibal and Ade, Harald},
	month = may,
	year = {2007},
	pages = {575--586},
}

@article{tumblestonInfluenceMolecularOrientation2014,
	title = {The influence of molecular orientation on organic bulk heterojunction solar cells},
	volume = {8},
	copyright = {2014 Springer Nature Limited},
	issn = {1749-4893},
	url = {https://www.nature.com/articles/nphoton.2014.55},
	doi = {10.1038/nphoton.2014.55},
	language = {en},
	number = {5},
	urldate = {2024-08-19},
	journal = {Nature Photonics},
	publisher = {Nature Publishing Group},
	author = {Tumbleston, John R. and Collins, Brian A. and Yang, Liqiang and Stuart, Andrew C. and Gann, Eliot and Ma, Wei and You, Wei and Ade, Harald},
	month = may,
	year = {2014},
	pages = {385--391},
}

@article{collinsResonantSoftXray2021,
	title = {Resonant soft {X}‐ray scattering in polymer science},
	volume = {60},
	copyright = {© 2021 The Authors. Journal of Polymer Science published by Wiley Periodicals LLC. This article has been contributed to by US Government employees and their work is in the public domain in the USA.},
	issn = {2642-4169},
	url = {https://onlinelibrary.wiley.com/doi/abs/10.1002/pol.20210414},
	doi = {10.1002/pol.20210414},
	language = {en},
	number = {7},
	urldate = {2023-09-09},
	journal = {Journal of Polymer Science},
	author = {Collins, Brian A. and Gann, Eliot},
	month = apr,
	year = {2022},
	note = {\_eprint: https://onlinelibrary.wiley.com/doi/pdf/10.1002/pol.20210414},
	pages = {1199--1243},
}

@article{wattsCalibratedNEXAFSSpectra2011,
	title = {Calibrated {NEXAFS} spectra of common conjugated polymers},
	volume = {134},
	issn = {0021-9606, 1089-7690},
	url = {https://pubs.aip.org/jcp/article/134/2/024702/966074/Calibrated-NEXAFS-spectra-of-common-conjugated},
	doi = {10.1063/1.3506636},
	language = {en},
	number = {2},
	urldate = {2025-12-01},
	journal = {The Journal of Chemical Physics},
	author = {Watts, B. and Swaraj, S. and Nordlund, D. and Lüning, J. and Ade, H.},
	month = jan,
	year = {2011},
	pages = {024702},
}

@article{grabnerMolecularWeightIndependentPolysoap2024,
	title = {Molecular {Weight}-{Independent} “{Polysoap}” {Nanostructure} {Characterized} via {In} {Situ} {Resonant} {Soft} {X}-ray {Scattering}},
	volume = {40},
	issn = {0743-7463},
	url = {https://doi.org/10.1021/acs.langmuir.3c03897},
	doi = {10.1021/acs.langmuir.3c03897},
	language = {en},
	number = {14},
	urldate = {2024-06-17},
	journal = {Langmuir},
	publisher = {American Chemical Society},
	author = {Grabner, Devin and Pickett, Phillip D. and McAfee, Terry and Collins, Brian A.},
	month = apr,
	year = {2024},
	pages = {7444--7455},
}

@article{sundayDepthProfilingChemical2026,
	title = {Depth profiling chemical changes in chemically amplified resists for {EUV} lithography},
	volume = {25},
	issn = {2708-8340},
	url = {https://www.spiedigitallibrary.org/journals/journal-of-micro-nanopatterning-materials-and-metrology/volume-25/issue-3/034603/Depth-profiling-chemical-changes-in-chemically-amplified-resists-for-EUV/10.1117/1.JMM.25.3.034603},
	doi = {10.1117/1.JMM.25.3.034603},
	language = {en},
	number = {03},
	urldate = {2026-08-24},
	journal = {Journal of Micro/Nanopatterning, Materials, and Metrology},
	publisher = {SPIE},
	author = {Sunday, Daniel F. and Dudenas, Peter and Ketkar, Priyanka and Murphy, Julia and Jaye, Cherno and Kline, R. Joseph and Singh, Gurpreet and Han, Eungnak and Doyle, Lauren and Gstrein, Florian},
	month = aug,
	year = {2026},
	pages = {1--13},
}

@article{mezgerMolecularOrientationSoft2011,
	title = {Molecular orientation in soft matter thin films studied by resonant soft x-ray reflectivity},
	volume = {83},
	url = {https://link.aps.org/doi/10.1103/PhysRevB.83.155406},
	doi = {10.1103/PhysRevB.83.155406},
	language = {en},
	number = {15},
	urldate = {2024-04-08},
	journal = {Physical Review B},
	publisher = {American Physical Society},
	author = {Mezger, Markus and Jérôme, Blandine and Kortright, Jeffrey B. and Valvidares, Manuel and Gullikson, Eric M. and Giglia, Angelo and Mahne, Nicola and Nannarone, Stefano},
	month = apr,
	year = {2011},
	pages = {155406},
}

@article{jiaoQuantitativeMorphologyPerformance2017,
	title = {Quantitative {Morphology}–{Performance} {Correlations} in {Organic} {Solar} {Cells}: {Insights} from {Soft} {X}‐{Ray} {Scattering}},
	volume = {7},
	copyright = {© 2017 WILEY-VCH Verlag GmbH \& Co. KGaA, Weinheim},
	issn = {1614-6840},
	shorttitle = {Quantitative {Morphology}–{Performance} {Correlations} in {Organic} {Solar} {Cells}},
	url = {https://onlinelibrary.wiley.com/doi/abs/10.1002/aenm.201700084},
	doi = {10.1002/aenm.201700084},
	language = {en},
	number = {18},
	urldate = {2024-08-27},
	journal = {Advanced Energy Materials},
	author = {Jiao, Xuechen and Ye, Long and Ade, Harald},
	month = sep,
	year = {2017},
	note = {\_eprint: https://onlinelibrary.wiley.com/doi/pdf/10.1002/aenm.201700084},
	pages = {1700084},
}

@article{adeNEXAFSMicroscopyResonant2008,
	title = {{NEXAFS} microscopy and resonant scattering: {Composition} and orientation probed in real and reciprocal space},
	volume = {49},
	issn = {0032-3861},
	shorttitle = {{NEXAFS} microscopy and resonant scattering},
	url = {https://www.sciencedirect.com/science/article/pii/S0032386107010270},
	doi = {10.1016/j.polymer.2007.10.030},
	language = {en},
	number = {3},
	urldate = {2023-04-27},
	journal = {Polymer},
	author = {Ade, Harald and Hitchcock, Adam P.},
	month = feb,
	year = {2008},
	pages = {643--675},
}

@article{henkeXRayInteractionsPhotoabsorption1993,
	title = {X-{Ray} {Interactions}: {Photoabsorption}, {Scattering}, {Transmission}, and {Reflection} at {E} = 50-30,000 {eV}, {Z} = 1-92},
	volume = {54},
	issn = {0092-640X},
	shorttitle = {X-{Ray} {Interactions}},
	url = {https://www.sciencedirect.com/science/article/pii/S0092640X83710132},
	doi = {10.1006/adnd.1993.1013},
	language = {en},
	number = {2},
	urldate = {2026-02-15},
	journal = {Atomic Data and Nuclear Data Tables},
	author = {Henke, B.L. and Gullikson, E.M. and Davis, J.C.},
	month = jul,
	year = {1993},
	pages = {181--342},
}

@article{yanCorrelatingEfficiencyNanomorphology2012,
	title = {Correlating the {Efficiency} and {Nanomorphology} of {Polymer} {Blend} {Solar} {Cells} {Utilizing} {Resonant} {Soft} {X}-ray {Scattering}},
	volume = {6},
	issn = {1936-0851},
	url = {https://doi.org/10.1021/nn204150f},
	doi = {10.1021/nn204150f},
	language = {en},
	number = {1},
	urldate = {2024-08-19},
	journal = {ACS Nano},
	publisher = {American Chemical Society},
	author = {Yan, Hongping and Collins, Brian A. and Gann, Eliot and Wang, Cheng and Ade, Harald and McNeill, Christopher R.},
	month = jan,
	year = {2012},
	pages = {677--688},
}

@misc{ALSRSOXSPxrreduce2026,
	title = {als-rsoxs/pxr-reduce},
	copyright = {MIT},
	url = {https://github.com/als-rsoxs/pxr-reduce},
	doi = {https://doi.org/10.5281/zenodo.22759048},
	urldate = {2026-09-14},
	publisher = {ALS RSOXS},
	month = may,
	year = {2026},
	note = {original-date: 2025-10-01T16:45:12Z},
}

@misc{labXrayAtlasWSU,
	title = {X-ray {Atlas} {\textbar} {WSU} {Carbon} {Lab}},
	url = {https://xrayatlas.wsu.edu},
	language = {en},
	urldate = {2026-07-11},
	journal = {X-ray Atlas},
}

@book{stohrNEXAFSSpectroscopy1992,
	series = {Springer {Series} in {Surface} {Sciences}},
	title = {Nexafs {Spectroscopy}},
	isbn = {978-3-642-08113-2},
	url = {https://link.springer.com/book/10.1007/978-3-662-02853-7},
	language = {EN},
	publisher = {Springer},
	author = {Stöhr, Joachim},
	year = {2010},
}

@article{wattsCalculationKramersKronigTransform2014,
	title = {Calculation of the {Kramers}-{Kronig} transform of {X}-ray spectra by a piecewise {Laurent} polynomial method},
	volume = {22},
	copyright = {© 2014 Optical Society of America},
	issn = {1094-4087},
	url = {https://opg.optica.org/oe/abstract.cfm?uri=oe-22-19-23628},
	doi = {10.1364/OE.22.023628},
	language = {en},
	number = {19},
	urldate = {2024-09-12},
	journal = {Optics Express},
	publisher = {Optica Publishing Group},
	author = {Watts, Benjamin},
	month = sep,
	year = {2014},
	pages = {23628},
}

@article{zhongProbingMorphologyChemistry2021,
	title = {Probing morphology and chemistry in complex soft materials with \textit{in situ} resonant soft x-ray scattering},
	volume = {33},
	issn = {0953-8984, 1361-648X},
	url = {https://iopscience.iop.org/article/10.1088/1361-648X/ac0194},
	doi = {10.1088/1361-648X/ac0194},
	number = {31},
	urldate = {2024-08-15},
	journal = {Journal of Physics: Condensed Matter},
	author = {Zhong, Wenkai and Liu, Feng and Wang, Cheng},
	month = aug,
	year = {2021},
	pages = {313001},
}

@article{zhangCharacterizationLatentImage2024,
	title = {Characterization of latent image of electron beam resist via critical-dimension resonant soft {X}-ray scattering},
	volume = {23},
	issn = {2708-8340, 2708-8340},
	url = {https://www.spiedigitallibrary.org/journals/journal-of-micro-nanopatterning-materials-and-metrology/volume-23/issue-4/044003/Characterization-of-latent-image-of-electron-beam-resist-via-critical/10.1117/1.JMM.23.4.044003.full},
	doi = {10.1117/1.JMM.23.4.044003},
	number = {04},
	urldate = {2026-01-15},
	journal = {Journal of Micro/Nanopatterning, Materials, and Metrology},
	publisher = {SPIE},
	author = {Zhang, Qi and Andrle, Kas and Chao, Weilun and Peng, Zhengxing and Holcomb, Warren and Miyakawa, Ryan and Kumar, Dinesh and Hexemer, Alexander and Naulleau, Patrick and La Fontaine, Bruno and Ruiz, Ricardo and Wang, Cheng},
	month = oct,
	year = {2024},
	pages = {1--10},
}

@article{stoneKramersKronigConstrainedModeling2012,
	title = {Kramers-{Kronig} constrained modeling of soft x-ray reflectivity spectra: {Obtaining} depth resolution of electronic and chemical structure},
	volume = {86},
	shorttitle = {Kramers-{Kronig} constrained modeling of soft x-ray reflectivity spectra},
	url = {https://link.aps.org/doi/10.1103/PhysRevB.86.024102},
	doi = {10.1103/PhysRevB.86.024102},
	language = {en},
	number = {2},
	urldate = {2026-09-30},
	journal = {Physical Review B},
	publisher = {American Physical Society},
	author = {Stone, Kevin H. and Valvidares, S. Manuel and Kortright, Jeffrey B.},
	month = jul,
	year = {2012},
	pages = {024102},
}

@article{rongpipiResonantXrayScattering2021,
	title = {Resonant {X}-ray scattering of biological assemblies},
	volume = {11},
	issn = {2159-6859, 2159-6867},
	url = {https://link.springer.com/10.1557/s43579-021-00020-4},
	doi = {10.1557/s43579-021-00020-4},
	language = {en},
	number = {1},
	urldate = {2024-09-25},
	journal = {MRS Communications},
	author = {Rongpipi, Sintu and Del Mundo, Joshua T. and Gomez, Enrique D. and Gomez, Esther W.},
	month = feb,
	year = {2021},
	pages = {1--17},
}

@article{mackeMagneticReflectometryHeterostructures2014,
	title = {Magnetic reflectometry of heterostructures},
	volume = {26},
	issn = {0953-8984},
	url = {https://doi.org/10.1088/0953-8984/26/36/363201},
	doi = {10.1088/0953-8984/26/36/363201},
	language = {en},
	number = {36},
	urldate = {2026-10-21},
	journal = {Journal of Physics: Condensed Matter},
	publisher = {IOP Publishing},
	author = {Macke, S and Goering, E},
	month = sep,
	year = {2014},
	pages = {363201},
}

@article{kuzmenkoKramersKronigConstrained2005,
	title = {Kramers–{Kronig} constrained variational analysis of optical spectra},
	volume = {76},
	issn = {0034-6748},
	url = {https://doi.org/10.1063/1.1979470},
	doi = {10.1063/1.1979470},
	language = {en},
	number = {8},
	urldate = {2026-09-30},
	journal = {Review of Scientific Instruments},
	author = {Kuzmenko, A. B.},
	month = aug,
	year = {2005},
	pages = {083108},
}

@article{grabnerResonantSoftXRay2025,
	title = {Resonant {Soft} {X}-{Ray} {Scattering} in {Polymer} {Materials}},
	volume = {55},
	issn = {1545-4118},
	url = {https://www.annualreviews.org/content/journals/10.1146/annurev-matsci-080323-040123},
	doi = {10.1146/annurev-matsci-080323-040123},
	language = {en},
	number = {1},
	urldate = {2026-09-30},
	journal = {Annual Review of Materials Research},
	publisher = {Annual Reviews},
	author = {Grabner, Devin and Heilman, Harlan and Patterson, Acacia and Melody, Tanner M. and Collins, Brian A.},
	month = jul,
	year = {2025},
	pages = {1--35},
}

@article{freychetReconstructingThreedimensionalLatent2019,
	title = {Reconstructing the three-dimensional latent image of extreme ultraviolet resists with resonant soft x-ray scattering},
	volume = {18},
	issn = {1932-5150, 1932-5134},
	url = {https://www.spiedigitallibrary.org/journals/journal-of-micro-nanolithography-mems-and-moems/volume-18/issue-2/024003/Reconstructing-the-three-dimensional-latent-image-of-extreme-ultraviolet-resists/10.1117/1.JMM.18.2.024003.full},
	doi = {10.1117/1.JMM.18.2.024003},
	number = {02},
	urldate = {2024-10-14},
	journal = {Journal of Micro/Nanopatterning, Materials, and Metrology},
	publisher = {SPIE},
	author = {Freychet, Guillaume and Cordova, Isvar A. and McAfee, Terry and Kumar, Dinesh and Pandolfi, Ronald J. and Anderson, Chris and Dhuey, Scott D. and Naulleau, Patrick and Wang, Cheng and Hexemer, Alexander},
	month = may,
	year = {2019},
	pages = {1--6},
}

@article{gannQuickNEXAFSTool2016,
	title = {\textit{{Quick} {AS} {NEXAFS} {Tool}} ( \textit{{QANT}} ): a program for {NEXAFS} loading and analysis developed at the {Australian} {Synchrotron}},
	volume = {23},
	issn = {1600-5775},
	shorttitle = {Quick {AS} {NEXAFS} {Tool} ({QANT})},
	url = {//journals.iucr.org/paper?rv5042},
	doi = {10.1107/S1600577515018688},
	language = {en},
	number = {1},
	urldate = {2024-09-12},
	journal = {Journal of Synchrotron Radiation},
	publisher = {International Union of Crystallography},
	author = {Gann, Eliot and McNeill, Christopher R. and Tadich, Anton and Cowie, Bruce C. C. and Thomsen, Lars},
	month = jan,
	year = {2016},
	pages = {374--380},
}

@article{ferronSpectralAnalysisResonant2017,
	title = {Spectral {Analysis} for {Resonant} {Soft} {X}-{Ray} {Scattering} {Enables} {Measurement} of {Interfacial} {Width} in {3D} {Organic} {Nanostructures}},
	volume = {119},
	url = {https://link.aps.org/doi/10.1103/PhysRevLett.119.167801},
	doi = {10.1103/PhysRevLett.119.167801},
	language = {en},
	number = {16},
	urldate = {2024-10-01},
	journal = {Physical Review Letters},
	publisher = {American Physical Society},
	author = {Ferron, Thomas and Pope, Michael and Collins, Brian A.},
	month = oct,
	year = {2017},
	pages = {167801},
}

@article{dudenasHowRSoXS2025,
	title = {How to {RSoXS}},
	volume = {163},
	issn = {0021-9606},
	url = {https://doi.org/10.1063/5.0267709},
	doi = {10.1063/5.0267709},
	language = {en},
	number = {6},
	urldate = {2025-08-20},
	journal = {The Journal of Chemical Physics},
	author = {Dudenas, P. J. and Flagg, L. Q. and Goetz, K. and Shapturenka, P. and Fagan, J. A. and Gann, E. and DeLongchamp, D. M.},
	month = aug,
	year = {2025},
	pages = {061501},
}

@misc{corbaeProbingCoordinationEnvironments2026,
	title = {Probing {Coordination} {Environments} in {Buried} {Oxides} of {Aluminum} {Josephson} {Junctions} by {Resonant} {X}-ray {Reflectivity}},
	url = {https://arxiv.org/abs/2603.01364v1},
	language = {en},
	urldate = {2026-10-21},
	journal = {arXiv.org},
	author = {Corbae, Paul and Abelson, Alex and Srivastava, Shivani and Lee, Heemin and Huang, Bevin and Lee, Lyrik R.-J. and Rash, Davis B. and Kuo, Cheng-Tai and Lu, Donghui and Pendharkar, Mihir and Alegria, Loren D. and Li, Tian T. and Ray, Keith G. and Harvey, Shannon P. and Mehta, Apurva and Schuster, David I. and Lordi, Vincenzo and Welander, Paul B. and Lee, Jun-Sik},
	month = mar,
	year = {2026},
}

@article{dipaloAttosecondAbsorptionReflection2024,
	title = {Attosecond absorption and reflection spectroscopy of solids},
	volume = {9},
	issn = {2378-0967},
	url = {https://doi.org/10.1063/5.0176656},
	doi = {10.1063/5.0176656},
	language = {en},
	number = {2},
	urldate = {2026-10-21},
	journal = {APL Photonics},
	author = {Di Palo, N. and Inzani, G. and Dolso, G. L. and Talarico, M. and Bonetti, S. and Lucchini, M.},
	month = feb,
	year = {2024},
	pages = {020901},
}

@article{delongchampResonantSoftXray2025,
	title = {Resonant {Soft} {X}-ray {Scattering} for {Organic} {Photovoltaics}},
	volume = {129},
	issn = {1520-6106},
	url = {https://pmc.ncbi.nlm.nih.gov/articles/PMC11973879/},
	doi = {10.1021/acs.jpcb.5c00362},
	language = {en},
	number = {13},
	urldate = {2026-01-09},
	journal = {The Journal of Physical Chemistry B},
	publisher = {American Chemical Society},
	author = {DeLongchamp, Dean M.},
	month = apr,
	year = {2025},
	pages = {3529--3545},
}

@techreport{biggsAnalyticalApproximationsXray1988,
	title = {Analytical approximations for x-ray cross sections {III}},
	url = {http://www.osti.gov/servlets/purl/7124946/},
	doi = {10.2172/7124946},
	language = {en},
	number = {SAND-87-0070, 7124946},
	urldate = {2026-09-30},
	author = {Biggs, F and Lighthill, R},
	month = aug,
	year = {1988},
	pages = {SAND--87--0070, 7124946},
}

@misc{zotero-item-2198,
	title = {Sub-monolayer tracking of molecular states at buried interfaces},
	publisher = {arXiv},
	author = {Heilman, Harlan and Biegler, Em and Adhikari, Sushil and Murcia, Victor and Melody, Tanner and Woodall, Fred and Thomsen, Lars and Alqahtani, Obaid and Collins, Brain A.},
	year = {2026},
	note = {arXiv[cond-mat]},
}

@article{murciaQuantitativeBondTraceableResonant2026,
	title = {Quantitative and {Bond}-{Traceable} {Resonant} {X}-{Ray} {Optical} {Tensors} of {Organic} {Molecules}},
	volume = {137},
	issn = {0031-9007, 1079-7114},
	url = {https://link.aps.org/doi/10.1103/rfgg-ffyz},
	doi = {10.1103/rfgg-ffyz},
	language = {en},
	number = {15},
	urldate = {2026-10-05},
	journal = {Physical Review Letters},
	author = {Murcia, Victor and Alqahtani, Obaid and Heilman, Harlan and Collins, Brian A.},
	month = oct,
	year = {2026},
	pages = {158001},
}

@book{kuzykNonlinearOpticsStudents2017,
	address = {North Charleston, SC},
	edition = {Second},
	title = {Nonlinear {Optics}: {A} {Student}'s {Perspective} -- {With} {Python} {Problems} and {Examples}},
	isbn = {979-8-5415-7897-3},
	publisher = {CreateSpace Independent Publishing Platform},
	author = {Kuzyk, Mark G.},
	year = {2023},
	note = {Added by Beaver: 2026-09-28},
}
\end{refsection}
\end{document}